\documentclass[12pt]{article}
\usepackage[margin=1.25in]{geometry}
\usepackage{setspace}
\usepackage{amsmath, amssymb}
\allowdisplaybreaks 
\usepackage{booktabs}
\usepackage{graphicx}
\usepackage{float}
\usepackage{xcolor}
\usepackage[round]{natbib}
\usepackage{hyperref}
\usepackage{enumitem}
\setlist[itemize]{itemsep=2pt, topsep=4pt}

\newcommand{\expec}[2][]{\ensuremath{\mathbb{E}_{{#1}}\left[ {#2} \right]}}
\newcommand{\hexpec}[2][]{\ensuremath{\hat{\mathbb{E}}_{{#1}}\left[ {#2} \right]}}
\graphicspath{{figs/}}

\title{Don't Differentiate Your Future Self: Deep Learning with Best-Response Gradients for a Markov Perfect Equilibrium\thanks{We thank Marlon Azinovic-Yang, Anmol Bhandari, Rachel Childers, Denizalp Goktas, Jesse Perla, Jan Rosa, Hikaru Saijo, Kjetil Storesletten, and Yucheng Yang for helpful comments and discussions.}}
\author{%
  Mahdi Ebrahimi Kahou\thanks{Department of Economics, Bowdoin College. Email: \texttt{m.ebrahimikahou@bowdoin.edu}.}
  \and
  Lilia Maliar\thanks{The Graduate Center, City University of New York. Email: \texttt{lmaliar@gc.cuny.edu}.}
}
\date{\today}

\ifdefined\hidenotes
  \newcommand{\mahdinote}[1]{\ignorespaces}
\else
  \newcommand{\mahdinote}[1]{\textbf{[Mahdi: #1]}}
\fi

\begin{document}
\maketitle

\begin{abstract}
\noindent The optimal growth model with quasi-geometric discounting, as a dynamic game,
has resisted reliable computation for a quarter century. We solve it with two ingredients,
the best-response gradient and the spectral bias of neural networks. The equilibrium condition, a generalized Euler
equation, contains the future self's marginal propensity to invest, the term that reflects
the game between the selves. In minimizing the residual of this
equation, the best-response gradient takes this term as given, as the current self does. It recovers the closed-form 
solution where one exists. Ordinary and Chebyshev polynomials and splines oscillate, while 
neural networks do not, due to their spectral bias. We show the same results hold in another 
dynamic game, the great fish war.


\end{abstract}

\section{Introduction}
\label{sec:intro}
\noindent Present bias is one of the oldest ideas in the economics of 
intertemporal choice. \citet{strotz1956} showed that unless discounting 
is exponential, the plan an agent chooses today is not the plan it will 
want to follow tomorrow, and \citet{phelps1968} and \citet{laibson1997}
gave the idea its quasi-geometric form, with present bias measured by a
parameter $\beta$.\footnote{\citet{samuelson1937} remarks on the possibility of time inconsistency and avoids it by assuming exponential discounting.} Following \citet{peleg1973}, we think of such an agent 
as a sequence of selves, each choosing today's consumption and taking the 
behavior of its future selves as given. A time-consistent policy is a 
Markov perfect equilibrium of this game. In the optimal growth model it is 
characterized by the generalized Euler equation (GEE) derived by \citet{krusell2002}.
The GEE contains the derivative of the policy evaluated at its own output,
the future self's marginal propensity to invest. At $\beta = 1$ this term
vanishes and the Euler equation becomes the standard one.

The derivative term changes the nature of the problem. \citet{judd2004} shows that,
as $\beta$ moves away from one, the GEE is a singular perturbation of the 
standard Euler equation. He proves that for small deviations from exponential 
discounting there is a unique smooth equilibrium near the exponential-discounting
solution. The theorem is local in $\beta$, and the analysis focuses on the deterministic model. Global numerical methods have 
been less reliable, and they get worse as the approximation is refined, the opposite of what approximation theory predicts. The steady-state procedure of \citet{krusell2002} 
has more spurious solutions as the order of approximation rises 
\citep{judd2004}, grid methods converge over a range of $\beta$ that 
shrinks as the grid is refined \citep{maliar2005}, and a spline projection 
is accurate with a few nodes and breaks down with many \citep{maliar2016ruling}. 
In each case, a more flexible approximation gives a worse solution.

Our contribution is two-fold. First, we provide a reliable method for solving
the GEE whose accuracy does not deteriorate as the approximation is refined.
We cast the problem as minimizing the squared residuals of the GEE on a grid
for capital and productivity, as in \citet{maliar2019will,maliar2021deep}, and
we approximate the capital policy with a deep neural network.\footnote{The code
and all results, including those not reported in the paper, are available at
\url{https://github.com/Mekahou/hyperbolic_best_response}.} In particular, we introduce the best-response gradient, which is motivated by the
game-theoretic nature of the problem. It is what distinguishes our method from
the standard approach in the emerging literature that solves functional
equations in macroeconomics with deep neural networks. The best-response
gradient holds fixed the future self's marginal propensity to invest, the term
introduced by quasi-geometric discounting, at each step of the optimization.
The standard approach, which we call the full gradient, differentiates through
all the terms. We document that the best-response gradient converges reliably
to the equilibrium policy, while the full gradient often fails silently to
converge to it. The best-response gradient is not specific to quasi-geometric
discounting. We also solve for the symmetric equilibrium of the great fish war
game of \citet{levhari1980}. As in the quasi-geometric problem, the derivative
of the unknown policy function appears in the GEE. The best-response gradient
reliably recovers the closed-form solution, while the full gradient does not.

Our second contribution is to establish the importance of deep neural networks
as the approximating family in solving this problem. To do this, 
we replace the neural network with three classical approximating families, 
ordinary polynomials, Chebyshev polynomials, and cubic splines, and keep 
everything else the same, including the best-response gradient. All three 
struggle to solve the problem, and they get worse as they become more flexible, 
while the accuracy of the neural network does not deteriorate as it becomes 
more flexible. The most flexible ones produce infeasible solutions, with 
negative values of the capital policy. Their failure is informative. 
As the classical approximating families become more flexible, their 
solutions oscillate. Oscillation has a classical remedy, Sobolev regularization,
which penalizes the curvature of the function.\footnote{Sobolev regularization adds a penalty on the squared second derivative of the function \citep{wahba1990}. It was developed for smoothing noisy data. Here we add the penalty to the squared residuals of the GEE.} We add a Sobolev penalty to the
cubic spline. With a small number of nodes, the regularized spline recovers 
the neural network solution, although it is less accurate. As the number of 
nodes grows, its accuracy slowly deteriorates. Deep neural networks do not 
need explicit regularization. Their approximate solutions do not oscillate. 
This is consistent with a phenomenon documented in the machine learning 
literature, called spectral bias \citep{rahaman2019,xu2020}. Neural networks 
optimized by gradient descent fit the low-frequency components of a function 
first and resist high-frequency oscillation.\footnote{\citet{kahou2024spooky} and \citet{kahou2024kernels} show that a
similar bias can be used to select the economically meaningful solution in
other dynamic models.} See
\citet{fernandezvillaverde2026} and \citet{juddschmedders2026} for a discussion
of the implicit bias of neural networks in economic applications.

Deep learning has become a standard tool for high-dimensional dynamic models in
economics. Applications
span a wide range, including heterogeneous-agent models with wealth inequality
\citep{han2022deepham},
financial frictions \citep{fernandezvillaverde2023}, New Keynesian models
\citep{kase2022estimating},
human capital accumulation \citep{jungerman2023, adenbaum2024learning},
search and matching \citep{DeepSAM}, discrete labor choice
\citep{maliar2022classification}, and overlapping generations models
\citep{achdou2026olg, azinovic2023economics},
built on neural network methods for functional equations \citep{maliar2019will, maliar2021deep,
azinovic2022deep, kahou2021exploiting}. What sets our
paper apart is the setting. Our problem is low-dimensional, with one or two state
variables. We show that deep
neural networks, due to their spectral bias, deliver a
reliable solution to a problem that has long resisted one.

To summarize, we cast the problem as the minimization of the GEE residual. We approximate the policy with a deep neural network and minimize the
squared residual on a grid. In the gradient of the objective function, we hold the future self's marginal
propensity to invest fixed. This best-response gradient, paired with the neural
network, recovers the equilibrium policy. Neither ingredient works on its own.
What matters is not only the approximating family but also how its parameters are
found.

The paper is organized as follows: Section~\ref{sec:gee} sets up the model and derives the GEE. Section~\ref{sec:approx} describes the method and the two gradients and compares them in the deterministic model with a closed-form solution. Section~\ref{sec:results} solves the stochastic model, Section~\ref{sec:families} turns to the classical approximating families, Section~\ref{sec:fishwar} studies the fish war game, and Section~\ref{sec:conclusion} concludes.

\section{The Generalized Euler Equation}
\label{sec:gee}
\paragraph{The Model.}
Time $t$ is discrete and infinite. The state is a pair $(k,\zeta)$ with the capital stock $k$ and the log productivity shock $\zeta$, following the first-order autoregressive process $\zeta' = \rho\zeta + \sigma\varepsilon'$ with $\varepsilon' \sim \mathcal{N}(0,1)$ i.i.d.\ and $\rho \in (0,1)$. Output is $e^{\zeta}f(k)$, capital depreciates at rate $d \in (0,1]$, and the resource constraint is
\begin{equation}
	\label{eq:budget}
	c = e^{\zeta}f(k) + (1-d)k - k',
\end{equation}
where $k'$ is next period's capital. The momentary utility function $u(c)$ is increasing in consumption $c$, strictly concave, and continuously differentiable. The production function $f(k)$ is increasing, concave, and continuously differentiable.

Preferences are \emph{quasi-geometric}, that is, the decision-maker at date $t$ chooses consumption streams by maximizing
\begin{equation}
	\label{eq:prefs}
	u(c_t) + \beta\, \expec[t]{\sum_{\tau=1}^{\infty} \delta^{\tau} u(c_{t+\tau})}, \qquad \beta \in (0,1],\ \delta \in (0,1).
\end{equation}
Here, the discount factor between today and tomorrow is $\beta\delta$, while that between any two future dates is $\delta$. For $\beta < 1$ the agent is \emph{present-biased} and the ranking of consumption plans is dynamically inconsistent. The date-$t+1$ plan that is optimal seen from date $t$ is not the one the date-$t+1$ decision-maker will carry out. At $\beta = 1$ preferences are geometric and the problem is a standard dynamic programming problem.

\paragraph{Equilibrium: A Game between Selves.}
Following \citet{peleg1973}, we treat the decision-maker at each date as a separate \emph{self}. Self $t$ chooses $c_t$, equivalently $k_{t+1}$, and cannot bind its successors, since there is no commitment technology. Self $t$ plays a dynamic game against its future selves, taking their behavior as given rather than choosing it. We restrict attention to stationary Markov strategies, so that every self uses the same time-invariant capital policy $K(k,\zeta)$, and the past matters only through the state.

\medskip
\noindent\textbf{Definition.} A \emph{Markov perfect equilibrium (MPE)} is a capital policy $K$ such that, when all future selves use $K$, the capital choice $K(k,\zeta)$ is optimal for the current self at \emph{every} state $(k,\zeta)$.
\medskip

\noindent In the definition, optimality of a policy rule is imposed at every point of the state space, not only along the equilibrium path, and a deviation simply moves the agent to another state at which $K$ already prescribes optimal play, so no subgame is left unconstrained.\footnote{\citet[Definition~4]{maliar2016ruling} call the same object a stationary Markov Nash equilibrium.} Such an equilibrium is \emph{time consistent} and requires \emph{no commitment}. If instead we considered a plan (called Ramsey) that is chosen once at date zero, then the object would be time inconsistent.

\paragraph{Recursive Formulation.}
To represent a self's problem recursively, two value functions are required, because the current self and its successors discount the future differently. Let $W$ be the value to the current self, and $V$ the continuation value delivered by future selves who follow $K$:
\begin{align}
	W(k,\zeta) &= \max_{k'}\ \Bigl\{ u\bigl(e^{\zeta}f(k) + (1-d)k - k'\bigr) + \beta\delta\, \expec{V(k',\zeta') \,\big|\, \zeta} \Bigr\}, \label{eq:W} \\[0.2em]
	V(k,\zeta) &= u\bigl(e^{\zeta}f(k) + (1-d)k - K(k,\zeta)\bigr) + \delta\, \expec{V(K(k,\zeta),\zeta') \,\big|\, \zeta}. \label{eq:V}
\end{align}
In \eqref{eq:W}, the continuation value is multiplied by $\beta$ because the current self discounts the utility of every future date by the additional factor $\beta$. Between any two consecutive future dates the discount factor is $\delta$, which is why $V$ discounts at $\delta$ alone. An equilibrium is a pair of value functions $(W,V)$ and a policy function $K$ such that $K$ attains the maximum in \eqref{eq:W} at every $(k,\zeta)$.

\paragraph{Differentiability, and the Derivation of the GEE.}
\emph{Assume} that $K$ is interior and continuously differentiable in $k$ and that $V$ is differentiable. This is an assumption on an equilibrium object, not on primitives. See the discussion below. The first-order condition of \eqref{eq:W} is
\begin{equation}
	\label{eq:foc}
	u'(c) = \beta\delta\, \expec{\frac{\partial V(k',\zeta')}{\partial k'} \,\bigg|\, \zeta}, \qquad k' = K(k,\zeta).
\end{equation}
Differentiating \eqref{eq:V} with respect to $k$, and noting that $k$ moves both current consumption and, through $K$, the state the next self inherits,
\begin{equation}
	\label{eq:env}
	\frac{\partial V(k,\zeta)}{\partial k} = u'(c)\Bigl[1-d+e^{\zeta}f'(k) - \frac{\partial K(k,\zeta)}{\partial k}\Bigr] + \delta\, \expec{\frac{\partial V(k',\zeta')}{\partial k'} \,\bigg|\, \zeta} \frac{\partial K(k,\zeta)}{\partial k}.
\end{equation}
This is where the policy-function derivative $\partial K/\partial k$ enters. It is absent from the standard envelope condition and survives here only because the next self's choice responds to the state it is handed. Using \eqref{eq:foc} to replace $\delta\,\expec{\partial V(k',\zeta')/\partial k' \,\big|\, \zeta}$ by $u'(c)/\beta$ in \eqref{eq:env}, we obtain
\begin{equation}
	\label{eq:envclean}
	\frac{\partial V(k,\zeta)}{\partial k} = u'(c)\Bigl[1-d+e^{\zeta}f'(k) + \tfrac{1-\beta}{\beta}\,\frac{\partial K(k,\zeta)}{\partial k}\Bigr].
\end{equation}
Substituting \eqref{eq:envclean}, taken one period ahead, into \eqref{eq:foc} gives the \emph{generalized Euler equation}, GEE,
\begin{equation}
	\label{eq:gee}
	u'(c) =  \delta \expec{u'(c')\biggl(\beta[1-d +e^{\zeta'}f'(k')] + (1-\beta) \frac{\partial K(k',\zeta')}{\partial k'}\biggr)\bigg|\zeta}.
\end{equation}
Equation \eqref{eq:gee} is a functional equation in $K$ that involves $K$, its derivative, and its composition with itself. It is not a difference equation in a sequence.

\paragraph{Interpretation.}
The left-hand side is the marginal cost of saving one more unit today. The right-hand side is its
discounted expected marginal benefit tomorrow. The
bracket is a sum of two terms weighted by the present-bias parameter $\beta$. The first,
$1-d+e^{\zeta'}f'(k')$, is the return on capital, undepreciated capital plus its marginal
product. The second, $\partial K(k',\zeta')/\partial k'$, is how much of an extra unit
tomorrow's self reinvests rather than consumes, its marginal propensity to invest. A present-biased self puts weight $1-\beta$ on this second term, because it values what tomorrow's self carries forward more than tomorrow's self does. At $\beta=1$ that weight is zero and the
equation collapses to the geometric Euler equation.

\paragraph{Related Literature.}
The idea of present bias and the inconsistency of preferences it creates goes back to \citet{strotz1956}, who worked with a general discount function and showed that exponential discounting is the only one under which the plan chosen today is still optimal when it is reconsidered later. The quasi-geometric form used here is due to \citet{phelps1968}, and \citet{laibson1997} brought it into individual consumption-saving. In that setting, \citet{harris2001} derive a version of \eqref{eq:gee}, their hyperbolic Euler relation, using the calculus of functions of bounded variation rather than assuming smoothness. \citet{krusellsmith2003} show that the deterministic growth model admits a continuum of step-function Markov perfect equilibria. For the problem with a constant interest rate, \citet{caowerning2018} give conditions under which every Markov perfect equilibrium agrees on whether the consumer saves or dissaves, regardless of wealth, even though the equilibrium itself need not be unique or smooth.

The evidence on the differentiability assumed above goes in both directions: \citet{chatterjee2016} show that with a strictly positive lower bound on wealth, no Markov perfect equilibrium with continuous decision rules exists, while \citet{balbus2015,balbus2018,balbus2022} obtain existence, and under restrictive transitions uniqueness by generalized Bellman methods that never differentiate the policy.

\paragraph{Why the GEE Has Resisted Computation for Twenty-Five Years.}
Interest in the problem revived with \citet{harris2001}, whose consumption-saving problem has no closed-form policy. In the twenty-five years since, no reliable method for solving \eqref{eq:gee} has been found. The failures of numerical methods are documented in the context of the optimal growth model which admits one, studied by \citet{krusell2002}. They arise in the three circumstances that ought to be the easiest. The first is $d=1$, where the closed-form solution is known. The second is $\beta$ close to one, where the time inconsistency is very small. The third is an iteration started from an initial guess close to the closed-form solution. The failure is therefore not a matter of a difficult calibration or a poor initial guess.

Moreover, the literature disagrees with itself about what it is looking for. Among perturbation-based methods, \citet{krusell2002}, using not standard perturbation but a method of their own construction, find a unique smooth solution, whereas \citet{judd2004} finds that uniqueness fails once the order of the approximation rises. In theory, \citet{krusellsmith2003} exhibit a continuum of equilibria supported by discontinuous decision rules, and \citet{chatterjee2016} show that on a truncated state space a continuous Markov perfect equilibrium may fail to exist at all.

The same failure appears with two different approximating families: 
accuracy falls as the degree of approximation rises. \citet{maliar2005} 
restrict attention to the interior solution, the one satisfying the 
Euler equation, and solve that equation on a grid. Where the closed-form 
solution is available the method reproduces it, and it agrees with the 
solution of \citet{krusell2002}. But the range of $\beta$ over which it 
converges shrinks as the grid is refined, and on a very fine grid it 
diverges even for $\beta$ within one percent of one. \citet{maliar2016ruling}
document the same phenomenon in a spline projection. The computed policy is accurate 
with a small number of grid points and breaks down as the number grows.
Accuracy deteriorates as the approximation becomes more flexible, the opposite of what approximation theory predicts. The explanation offered in the grid-based case is 
that a coarse grid imposes smoothness. With few nodes the candidate policy is close to a cubic. As nodes are added it acquires curvature and becomes non-smooth and oscillatory.


In the present paper, we argue that the difficulty of finding the solution lies not only in the approximating family but also in the GEE interpretation, and that the structural reason is visible in \eqref{eq:gee} itself. It is not a difference equation in a sequence but a functional equation containing $K$, its derivative, and its composition with itself. The derivative term $\partial K(k',\zeta')/\partial k'$ evaluated at $k' = K(k,\zeta)$ is the unknown differentiated at its own output. Its coefficient is proportional to $1-\beta$ and vanishes at $\beta = 1$, which is why the standard model never encounters the term. We show that the same symbol $K$ therefore plays two roles at once. The level $K(k,\zeta)$ is \emph{today's} choice, made by the current self. The slope $\partial K(k',\zeta')/\partial k'$ evaluated at $k' = K(k,\zeta)$ is the marginal propensity to invest of \emph{tomorrow's} self, which the current self takes as given and does not choose. Our claim is that a solution method should do as the agent does and hold that slope fixed when differentiating. In contrast, a method that differentiates through it treats the slope as something the current self chooses. In our experiments, holding the slope fixed is what allows a deep neural network to find the equilibrium.

\citet{maliar2016ruling} also show that the envelope condition admits a continuum of smooth solutions, one for each integration constant, so the envelope condition alone does not select a differentiable Markov perfect equilibrium. They rule that continuum out by imposing the boundary condition $K(0)=0$, and their algorithms then return the closed-form solution. It turns out, however, that the boundary condition is not what made them work: their method holds the future self's best response fixed while iterating, and it is that which selects the closed-form solution.
\section{Numerical Method}
\label{sec:approx}
We approximate the capital policy $K(k,\zeta)$
with a parametric function, $K(k,\zeta) \approx \hat{K}(k,\zeta;\theta)$, where $\theta$
denotes the parameters of the approximating function.
For instance, for a neural network, $\theta$ are the weights and biases,
and for a polynomial or a spline, the coefficients.

Given a capital policy $\hat{K}(k,\zeta;\theta)$, the budget constraint defines the consumption function
\begin{equation}
	\hat{C}(k,\zeta;\theta) \equiv e^\zeta f(k) + (1-d) k - \hat{K}(k,\zeta;\theta).
\end{equation}
Substituting $\hat{K}(\cdot\,;\theta)$ and $\hat{C}(\cdot\,;\theta)$ into the GEE defines the generalized Euler residual. With log utility, $u'(c) = 1/c$, we divide the equation by $u'(c)$ so that the residual is unit free and equals zero at a solution,
\begin{equation}
	\label{eq:residuals-general}
	r(k,\zeta;\theta) \equiv \delta \hexpec{\frac{\hat{C}(k,\zeta;\theta)}{\hat{C}(k',\zeta';\theta)}\biggl(\beta[1-d +e^{\zeta'}f'(k')] + (1-\beta) \frac{\partial \hat{K}(k',\zeta';\theta)}{\partial k'}\biggr)\bigg|\zeta} - 1,
\end{equation}
where $k' = \hat{K}(k,\zeta;\theta)$ and $\hexpec{\cdot\,\big|\,\zeta}$ is the
expectation operator, approximated numerically. To solve the problem,
we evaluate the residual on a grid $\mathcal{D}$ of $N$ points in the state space
$[k_{\min}, k_{\max}] \times [\zeta_{\min}, \zeta_{\max}]$, which we call the \emph{training grid}.
The loss is the mean squared residual over the training grid,
%
%
\begin{equation}
	\label{obj:loss}
	\mathcal{L}(\theta) = \frac{1}{N}\sum_{(k,\zeta)\in\mathcal{D}} r(k,\zeta;\theta)^2,
\end{equation}
and the solution is a parameter vector $\theta$ that minimizes $\mathcal{L}$. We refer to this minimization as \emph{training}. After training, we evaluate the residual on a separate set of points, the \emph{test grid}, to assess the solution away from the points used in training.


\subsection{Full Gradient and Best-Response Gradient}
\label{sec:gradients}
Following \citet{maliar2019will, maliar2021deep}, we minimize the loss function in \eqref{obj:loss} with a gradient-based method, which requires the derivative of the loss function with respect to $\theta$. The residual depends on $\theta$ in two ways, (1) through today's policy and consumption and through tomorrow's capital $k' = \hat{K}(k,\zeta;\theta)$ and consumption $\hat{C}(k',\zeta';\theta)$, and (2) through the future self's marginal propensity to invest $\partial \hat{K}(k',\zeta';\theta)/\partial k'$. To separate the two, we write the parameters in the second as $\bar{\theta}$ and define
\begin{equation}
	\label{eq:resid-two}
	R(k,\zeta;\theta,\bar{\theta}) \equiv \delta \hexpec{\frac{\hat{C}(k,\zeta;\theta)}{\hat{C}(k',\zeta';\theta)}\biggl(\beta[1-d +e^{\zeta'}f'(k')] + (1-\beta) \left.\frac{\partial \hat{K}(k',\zeta';\bar{\theta})}{\partial k'}\right|_{k'=\bar{k}'}\biggr)\bigg|\zeta} - 1,
\end{equation}
where $k' = \hat{K}(k,\zeta;\theta)$ and $\bar{k}' = \hat{K}(k,\zeta;\bar{\theta})$. The parameters $\bar{\theta}$ enter only through the future self's marginal propensity to invest, and setting $\bar{\theta} = \theta$ recovers the generalized Euler residual $r(k,\zeta;\theta)$ defined in \eqref{eq:residuals-general}, that is, $R(k,\zeta;\theta,\theta) \equiv r(k,\zeta;\theta)$. We define two gradients, the full gradient and the best-response gradient.

\paragraph{Full Gradient.}
The \emph{full gradient} is the total derivative of the residual with respect to 
$\theta$, $\nabla_\theta r(k,\zeta;\theta)$. With the full gradient, the gradient of the loss \eqref{obj:loss} is
\begin{align}
	\label{eq:full-grad-loss}
	\nabla_\theta \mathcal{L}(\theta) &= \frac{2}{N}\sum_{(k,\zeta)\in\mathcal{D}} r(k,\zeta;\theta)\, \nabla_\theta r(k,\zeta;\theta) .
\end{align}

\paragraph{Best-Response Gradient.}
We introduce the \emph{best-response gradient} as the gradient that holds $\bar{\theta}$ fixed at the current $\theta$,
\begin{align}
	\label{eq:br-grad}
	\nabla^{\mathrm{BR}}_\theta r(k,\zeta;\theta) &\equiv \nabla_\theta R(k,\zeta;\theta,\bar{\theta})\Big|_{\bar{\theta}=\theta} .
	\intertext{With the best-response gradient, the gradient of the loss \eqref{obj:loss} is}
	\label{eq:br-grad-loss}
	\nabla^{\mathrm{BR}}_\theta \mathcal{L}(\theta) &\equiv \frac{2}{N}\sum_{(k,\zeta)\in\mathcal{D}} r(k,\zeta;\theta)\, \nabla^{\mathrm{BR}}_\theta r(k,\zeta;\theta) .
\end{align}
Everything else, including $k'$ and $\hat{C}(k',\zeta';\theta)$, is differentiated 
exactly as in the case of the full gradient. In automatic differentiation, it amounts 
to a stop-gradient on the single term
$\left.\partial \hat{K}(k',\zeta';\bar{\theta})/\partial k'\right|_{k'=\bar{k}'}$.\footnote{In reinforcement learning, the same type of gradient is called a \emph{semi-gradient}.}

The term \emph{best response} comes from the game between selves. Holding $\bar{\theta}$ fixed in the gradient is the computational form of taking the future self's marginal propensity to invest as given. This is the strategic term of the GEE, which is absent under geometric discounting, $\beta = 1$. Each step of the optimization moves today's policy toward its best response to the future self's marginal propensity to invest as currently conjectured, and the conjecture is then refreshed with the new $\theta$. Both gradients are built from the same residual and the same loss, so they agree on which $\theta$ attain the absolute minimum of the loss, which is zero. They differ only in the direction of each optimization step, and therefore in the path that $\theta$ follows during the optimization.

\subsection{Deterministic Model with a Closed-Form Solution}
\label{sec:illustration}
In this section we consider the deterministic model with full depreciation, $d = 1$, where the capital policy has an exact closed-form solution. With log utility and Cobb-Douglas production $f(k) = k^\alpha$, the solution is
\begin{equation}
	\label{eq:closedform}
	K(k) = \frac{\alpha\beta\delta}{1 - \alpha\delta(1-\beta)}\, k^{\alpha},
\end{equation}
so every approximate policy can be compared against the truth. With $d = 1$, the consumption function is $\hat{C}(k;\theta) = f(k) - \hat{K}(k;\theta)$ and the residual function reduces to
\begin{equation}
	\label{eq:resid-det}
	r(k;\theta) = \delta\, \frac{\hat{C}(k;\theta)}{\hat{C}(k';\theta)} \biggl[\beta f'(k') + (1-\beta)\, \frac{\partial \hat{K}(k';\theta)}{\partial k'}\biggr] - 1,
\end{equation}
where $k' = \hat{K}(k;\theta)$, with the loss equal to the mean of $r(k;\theta)^2$ over the grid, as in \eqref{obj:loss}.

\begin{table}[H]
	\centering
	\begin{tabular}{llc}
		\toprule
		Parameter & Description & Value \\
		\midrule
		$\alpha$ & Capital share & $0.36$ \\
		$\delta$ & Discount factor & $0.95$ \\
		$\beta$  & Present-bias weight & $0.5$ \\
		$d$      & Depreciation rate & $\{1,\ 0.1\}$ \\
		$\rho$   & Shock persistence & $0.95$ \\
		$\sigma$ & Shock standard deviation & $0.01$ \\
		\bottomrule
	\end{tabular}
	\caption{Baseline calibration. The utility function is logarithmic and the production function is Cobb-Douglas, $f(k) = k^\alpha$. The depreciation rate takes the value $d = 1$ (full depreciation, closed-form solution available) or $d = 0.1$ (partial depreciation), as noted in each experiment.}
	\label{tab:calibration}
\end{table}

\begin{figure}[!t]
	\centering
	\includegraphics[width=\textwidth]{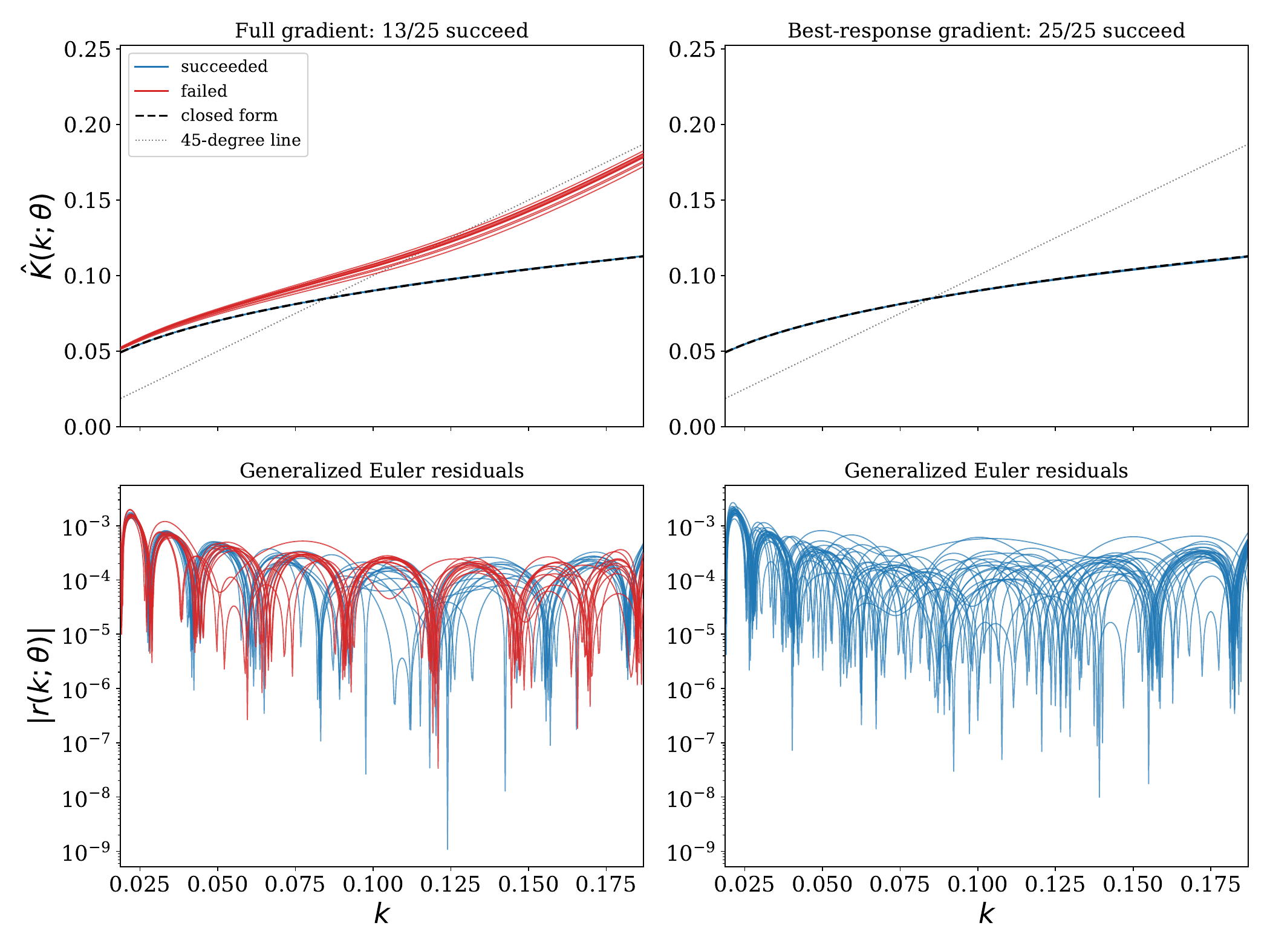}
	\caption{Best-response versus full gradient in the deterministic case with $d = 1$. The full gradient yields silent failures, with low residuals and wrong policies.}
	\label{fig:full-vs-br}
\end{figure}

\paragraph{Implementation Details.} We parameterize the capital policy $K$ with a neural network $\hat{K}(\cdot\,;\theta)$ with two hidden layers of $128$ tanh units and a softplus output layer, so the capital policy is positive. The values of $\alpha$, $\beta$, and $\delta$ are those in Table~\ref{tab:calibration}, and $d = 1$. We use $30$ equally spaced points for capital on
 $[0.1\,\bar{k}, \bar{k}]$, where $\bar{k} = \left((1/\delta - 1 + d)/\alpha\right)^{1/(\alpha-1)}$
 is the steady state of the geometric ($\beta = 1$) model.
 A present-biased agent saves less, so $\bar{k}$ bounds the relevant
 state space from above.
The parameters of the hidden layers are initialized at random, and the output
layer is initialized at zero. A seed is the number that fixes this random draw, 
so each seed gives a different starting value of $\theta$ for the optimization, 
although every seed starts from the same constant policy 
$\hat{K}(\cdot\,;\theta) = \log 2$. The loss is not convex in $\theta$, 
so in principle different starting points can lead the optimization to different 
policies. We therefore repeat the experiment with $25$ seeds for each gradient, 
the same seeds for both, using Adam with learning rate $10^{-3}$ decayed by a 
factor of $0.99$ every $100$ epochs, and stop when the loss falls below $10^{-7}$.
Every seed reaches the tolerance, with both gradients. After training, we evaluate the generalized Euler residual \eqref{eq:resid-det} off the grid, on a test set of $500$ equally spaced points of the same interval, and compare each trained policy with the closed-form solution \eqref{eq:closedform}. Figure~\ref{fig:full-vs-br} shows the results.

\paragraph{Numerical Results.} The top row of Figure~\ref{fig:full-vs-br} shows 
the trained policies, one curve per seed (random initialization), against the 
closed-form solution. With the full gradient, $13$ of $25$ seeds recover the 
closed-form solution and $12$ do not. With the best-response gradient, all $25$ 
seeds recover the closed-form solution with a very high accuracy 
(a median maximum relative error of $1.8 \times 10^{-3}$). The correct policies 
are shown in blue and the incorrect ones in red. The bottom row shows why the 
failures are silent. It plots the absolute generalized Euler residuals of each 
policy on the test grid, on a scale shared across the two columns. The residuals 
of the failed policies are just as small as the residuals of the correct ones. 
The training loss and the test residuals give no sign of which policies have 
failed. 

\paragraph{Robustness.} As discussed in Section~\ref{sec:gee}, the accuracy of earlier methods deteriorates as the grid is refined, the opposite of what approximation theory predicts. The best-response gradient does not have this problem. We repeat the experiment on grids of $15$, $150$, and $300$ points. The best-response gradient recovers the closed-form solution on each grid, and its accuracy improves with the number of grid points, in line with approximation theory (Figure~\ref{fig:grid-size} in Appendix~\ref{app:reliability}). The best-response gradient is also robust to the choice of activation function. When we replace tanh with the sigmoid or SiLU activation 
function, the best-response gradient again succeeds for all $25$ seeds, and the 
full gradient succeeds for none (Table~\ref{tab:activation} in Appendix~\ref{app:reliability}). Tanh is the most favorable case for the full gradient.\footnote{We do not use activations with a kink, such as ReLU. The GEE contains the derivative of the policy with respect to capital, and a kink makes that derivative discontinuous.}


\paragraph{How Reliable Is the Best-Response Gradient?} Training a deep neural network is a non-convex stochastic problem, which is initialized from a random draw of the parameters, so no training method comes with a theoretical guarantee of convergence. In the main experiments of this paper, all $25$ seeds recover the solution under the best-response gradient. Under a weaker present bias, $\beta = 0.75$, and a smaller network the best-response gradient can fail for some seeds. Table~\ref{tab:reliability} in Appendix~\ref{app:reliability} reports such a case. Its success rate rises with the number of parameters, reaching $25$ of $25$ at the largest network we tried. It is important to note that in this experiment the best-response gradient outperforms the full gradient.

\section{Stochastic Model}
\label{sec:results}
This section presents the results for the stochastic model. The full gradient also fails in the stochastic case, and the failure is more severe there. We do not report those results here. They can be found in the paper's GitHub repository, \url{https://github.com/Mekahou/hyperbolic_best_response}.
For the rest of the paper, every result is computed with the best-response gradient.
We consider two cases. The first is full depreciation, $d = 1$, where the closed-form solution of the previous section extends to the stochastic model and serves as a basis for a comparison with numerical solutions. The second is partial depreciation, $d \neq 1$, where no closed-form solution exists. Robustness checks for both cases are collected in Appendix \ref{app:stochastic-robustness}.

\paragraph{Implementation Details.} In both cases the economic parameters are those of Table~\ref{tab:calibration}. To approximate the conditional expectation we use $7$ Gauss-Hermite quadrature nodes.\footnote{With $M$ nodes $\xi_m$ and normalized weights $w_m$ that sum to one, the nodes of the shock are $\zeta'_m = \rho\zeta + \sqrt{2}\,\sigma\,\xi_m$ and $\hexpec{g(\zeta')\big|\zeta} = \sum_{m=1}^{M} w_m\, g(\zeta'_m)$ for any function $g$.} We use a neural network with two hidden layers with $128$ units each. The hidden layers use the {\it Tanh} activation function and the output layer uses the {\it Softplus} activation function to ensure positivity. The parameters of the hidden layers are initialized at random, and the output layer is initialized at zero, so every seed starts from the same constant policy $\hat{K}(\cdot\,;\theta) = \log 2$ and the seeds differ only in their hidden layers. The training grid is the Cartesian product of $20$ equally spaced points on $[0.1\bar{k}, \bar{k}]$ for capital and $7$ equally spaced points on $[-2\sigma_\zeta, 2\sigma_\zeta]$ for the shocks, where $\sigma_\zeta = \sigma/\sqrt{1-\rho^2}$ is the ergodic standard deviation of the shock, a total of $140$ points. Both state variables are normalized onto $[-1,1]$ over the training grid before they enter the neural network as inputs.\footnote{The normalized inputs are $\tilde{k} = 2(k - k_{\min})/(k_{\max} - k_{\min}) - 1$ and $\tilde{\zeta} = \zeta/(2\sigma_\zeta)$. The derivative $\partial \hat{K}(\cdot\,;\theta)/\partial k$ in the residual is with respect to $k$, not $\tilde{k}$, and automatic differentiation accounts for the change of variable.} The test grid is $100$ equally spaced points on $[0.1\bar{k}, \bar{k}]$ for capital, at three levels of the shock, $\zeta = 0$ and $\zeta = \pm 1.5\sigma_\zeta$.

\subsection{Full Depreciation: Convergence with a Closed-Form Solution} In this case, the GEE admits the closed-form solution
\begin{equation}
	\label{eq:closedform-stoch}
	K(k,\zeta) = \frac{\alpha\beta\delta}{1 - \alpha\delta(1-\beta)}\, e^{\zeta} k^{\alpha}.
\end{equation}
The generalized Euler residual is given by \eqref{eq:residuals-general} with $d = 1$.

\begin{figure}[!t]
	\centering
	\includegraphics[width=\textwidth]{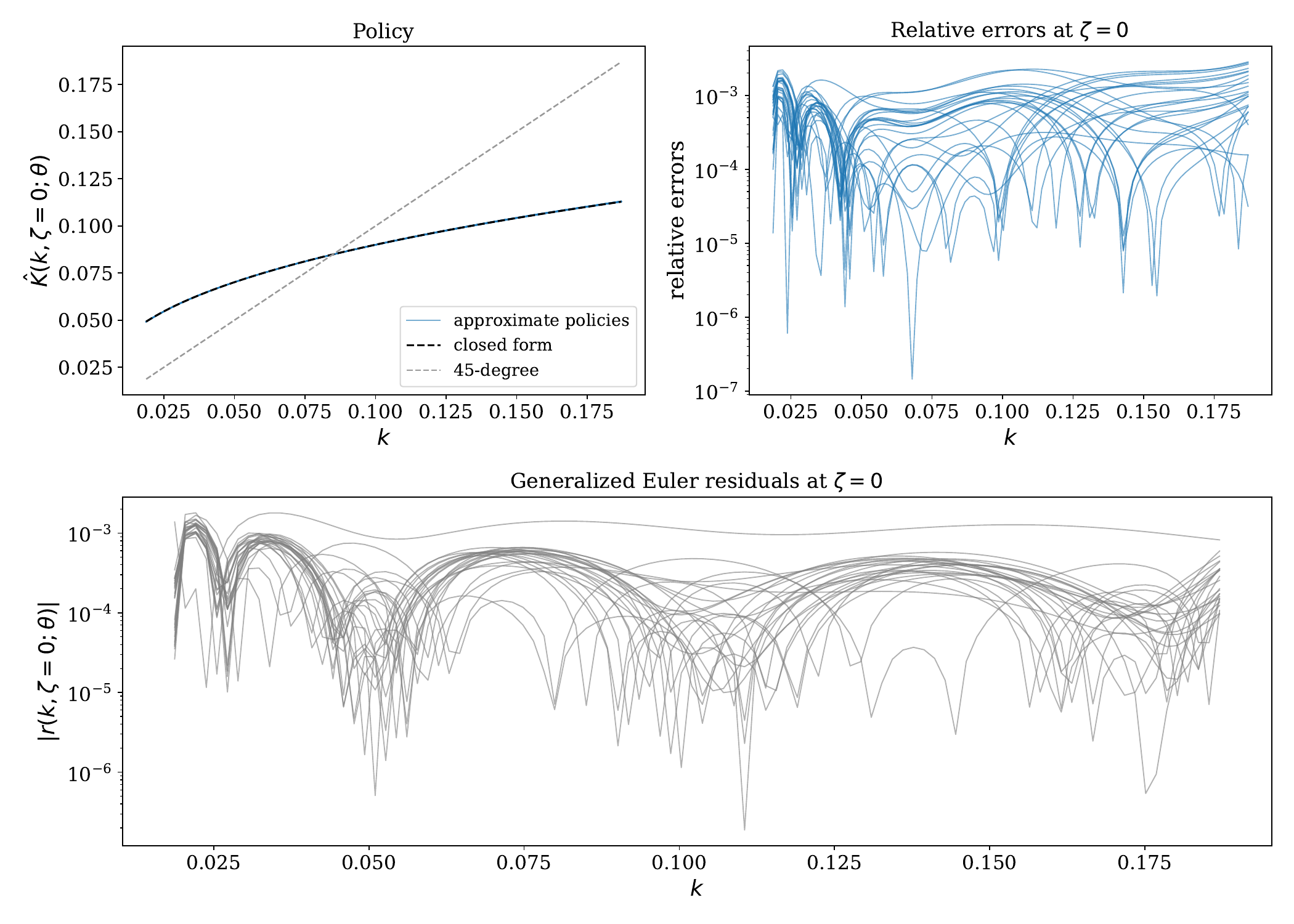}
	\caption{The stochastic case with full depreciation, $d = 1$, at $\zeta = 0$. All $25$ seeds recover the closed-form solution \eqref{eq:closedform-stoch} with a very high accuracy.}
	\label{fig:stoch-d1-band}
\end{figure}

Figure~\ref{fig:stoch-d1-band} shows the results for a fixed level of shock, $\zeta = 0$. The top left panel shows the closed-form solution and the $25$ approximate policies on the test grid. The deep neural network accurately recovers the closed-form solution. All policies are plotted in the left panel, but the differences between them are not visible due to the accuracy of the deep learning solutions. The top right panel shows the absolute value of the relative errors for the capital policy, defined as $ \left|\tfrac{\hat{K}(k,\zeta;\theta)-K(k,\zeta)}{K(k,\zeta)}\right|$. Across all seeds and all points on the test data, the relative errors stay below $2.9 \times 10^{-3}$. The bottom panel shows the absolute value of the generalized Euler residuals, defined in \eqref{eq:residuals-general}, as a function of capital evaluated at $\zeta = 0$.

\paragraph{What the Full Depreciation Case Establishes.} The results of the full depreciation experiments, deterministic (Figure~\ref{fig:full-vs-br}), stochastic (Figure~\ref{fig:stoch-d1-band}), and for other shock levels and different levels of impatience in the appendix (Figures~\ref{fig:stoch-d1-pm}, \ref{fig:rob-d1-b075}, and~\ref{fig:rob-d1-b025}), establish that the best-response gradient method combined with deep neural networks can accurately solve the problem. Both ingredients are needed. The full gradient fails for many seeds with the same neural network (Figure~\ref{fig:full-vs-br}), and we show in Section~\ref{sec:families} that ordinary polynomials, Chebyshev polynomials, and splines cannot match the accuracy of the neural network.

\subsection{Partial Depreciation: Convergence with No Closed-Form Solution}
In this section, we solve the same problem for the partial depreciation case, where no closed-form solution exists. Everything, from the neural network architecture and the construction of the training data to the economic parameters, is the same. The only difference is the depreciation rate, which we set at $d = 0.1$.

The residuals are described in \eqref{eq:residuals-general} and the loss function is the mean of the squared residuals across the training data, as defined in \eqref{obj:loss}. Since there is no closed-form solution in this case, we cannot report relative errors. Instead we report the absolute value of the generalized Euler residuals, $|r(k,\zeta;\theta)|$, which is common in the computational literature.

\begin{figure}[!t]
	\centering
	\includegraphics[width=\textwidth]{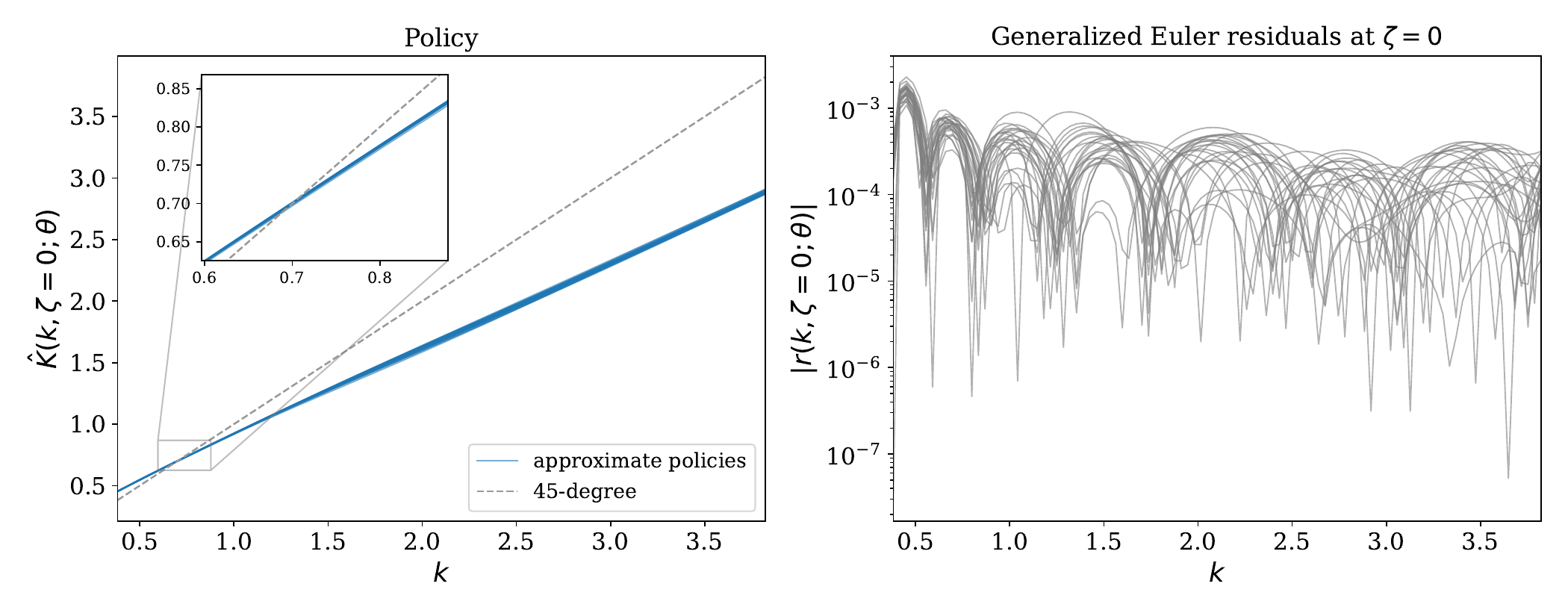}
	\caption{The stochastic case with partial depreciation, $d = 0.1$, at $\zeta = 0$. All $25$ seeds agree on the same policy.}
	\label{fig:stoch-d01-band}
\end{figure}
Figure~\ref{fig:stoch-d01-band} shows the results of the stochastic problem with partial depreciation $d=0.1$ evaluated at shock level $\zeta = 0$. The left panel shows all $25$ policies and the right panel shows the absolute value of the generalized Euler residuals as defined in \eqref{eq:residuals-general}. The $25$ seeds differ only in their initialization, and their approximate policies are indistinguishable in the left panel. The median of the generalized Euler residuals is $2.0 \times 10^{-4}$. Across all seeds and all points on the test data at $\zeta = 0$, the residuals stay below $2.3 \times 10^{-3}$. The generalized Euler residuals are in the same range as in the full depreciation case.

\paragraph{Continuity of the Solutions in the Depreciation Rate.} In the case of partial depreciation, $d \neq 1$, to further test whether our method delivers the right approximate solution we study how the capital policies behave as we change the depreciation rate from the case of full depreciation, $d = 1$, where a closed-form solution exists. We solve the model at four intermediate depreciation rates, $d \in \{0.9, 0.7, 0.5, 0.3\}$.

The only thing we change is the training grid for capital. In all the other experiments we sample from $[0.1\bar{k}, \bar{k}]$, where $\bar{k} = \left((1/\delta - 1 + d)/\alpha\right)^{1/(\alpha-1)}$ is the steady state of the geometric discounting version of the problem ($\beta = 1$). This steady state depends on the depreciation rate, so we use the union of these intervals across the four values of $d$ as the sampling space. To be precise, we sample $20$ points from $[0.1\bar{k}(d=1), \bar{k}(d = 0.3)] = [0.019, 1.033]$. Given that this interval is relatively large, we space these points logarithmically.

\begin{figure}[!t]
	\centering
	\includegraphics[width=\textwidth]{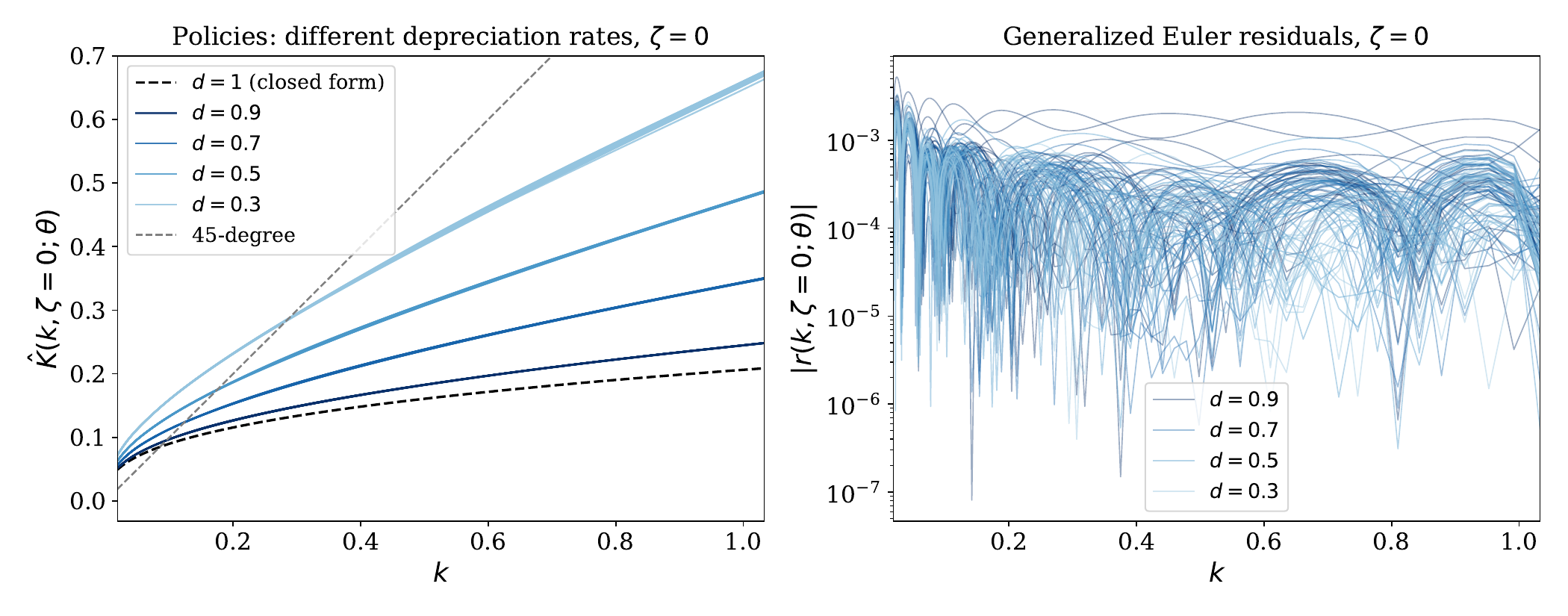}
	\caption{The stochastic case with partial depreciation, $d \in \{0.9, 0.7, 0.5, 0.3\}$, at $\zeta = 0$. All $25$ seeds agree on the same policy at every depreciation rate, and the policies vary smoothly with the depreciation rate. The dashed line is the closed-form solution \eqref{eq:closedform-stoch} at $d = 1$.}
	\label{fig:dsweep}
\end{figure}

Figure~\ref{fig:dsweep} shows the results for the stochastic case with different depreciation rates. The left panel shows the policies for each depreciation rate, $25$ seeds each. The right panel shows the generalized Euler residuals, which are low and of the same order of magnitude as in the full depreciation case. These results show that the policies vary smoothly with the depreciation rate, which serves as another test that our method delivers the correct approximate solution.

\paragraph{A Reliable Approximate Solution.} Across the partial depreciation experiments, at $\zeta = 0$ (Figure~\ref{fig:stoch-d01-band}), across depreciation rates (Figure~\ref{fig:dsweep}), and for other shock levels and a different level of impatience in the appendix (Figures~\ref{fig:stoch-d01-pm} and~\ref{fig:rob-d01-b075}), all seeds converge to the same policy, the generalized Euler residuals stay in the same range as in the full depreciation case, and the policies vary smoothly from the full depreciation case, where the closed-form solution is available. Taken together, these results show that the best-response gradient method combined with deep neural networks solves the problem where no benchmark exists.

\section{Classical Approximating Families: Failure, Remedy, and Why Neural Networks Work}
\label{sec:families}
In the previous sections we showed that deep neural networks combined with the best-response gradient can accurately solve the problem, in both the deterministic and stochastic settings. The natural question is what role the neural network is playing in driving these results. In this section we address three questions: (1) Can the same results be achieved with other families of functions, such as ordinary polynomials, Chebyshev polynomials, and splines? We call these the classical approximating families. (2) If these families fail, can their failures be remedied? (3) Can the answers to the first and second questions shed light on why deep neural networks succeed at solving this problem? A full understanding of the properties of deep neural networks remains an open question in computer science and mathematics \citep[][ch.~20]{zhang2021understanding, prince2023understanding}.

To answer these questions we focus on the simplest case with no closed-form solution, a deterministic model with partial depreciation, $d = 0.1$. The neural network solution for this case is reported in Appendix~\ref{app:deterministic}. If the classical approximating families struggle in this simple case, we do not expect them to do better in the stochastic case with partial depreciation. To isolate the role of the approximating family, we hold everything else fixed. We use the same training grid of $30$ points on $[0.1\bar{k},\bar{k}]$, the same best-response gradient, the same Adam optimizer and stopping rule, and the same evaluation on a test grid of $500$ points. The only change is the approximating family. Instead of the neural network we use ordinary polynomials, Chebyshev polynomials, and cubic splines. As before, consumption is defined from the budget constraint, so each family approximates only the capital policy. Any difference in the results is therefore solely due to the approximating family.

We present the cubic spline in the main text and defer the ordinary and Chebyshev polynomials to Appendix~\ref{app:classical-poly}. Overall, our finding is that the classical approximating families struggle to solve the problem. To be more specific, they cannot obtain the same accuracy as the neural network, and they become less accurate as we increase the number of parameters. We show results for splines with $7$, $17$, $31$, and $49$ nodes. The number of parameters equals the number of nodes. As with the neural network, the capital policy is initialized at a feasible, positive value, so the implied consumption is positive.\footnote{The value of the policy function at each node is initialized to half the smallest resource level on the grid, $\underline{y} = \min_{k \in \mathcal{D}} \bigl[ f(k) + (1-d)\,k \bigr]$, perturbed by up to $10$ percent. This gives us a nearly flat, feasible starting policy, positive on the whole grid, with the seeds differing only through the perturbation. The perturbation across seeds can be thought of as a multi-start search, where the same problem is solved from several random starting points. This initialization is comparable to the neural network, which also starts from a flat, feasible constant.}

We build the cubic spline on $n$ equally spaced nodes $s_1 < \dots < s_n$ on the state interval $[0.1\bar{k}, \bar{k}]$, which divide it into the subintervals $[s_i, s_{i+1}]$, and on each subinterval the policy $\hat{K}(k;\theta)$ is a cubic polynomial in $k$. These nodes are separate from the $30$ training points, so we can raise the flexibility of the spline by adding nodes without changing the training grid. We use a \emph{natural} cubic spline, so the cubic pieces join with continuous value, first derivative, and second derivative at the interior nodes, and the second derivative vanishes at the two endpoints. These conditions leave exactly $n$ free parameters, the values of the policy at the nodes $\theta_i = \hat{K}(s_i;\theta)$, which we choose to minimize the generalized Euler residual.

\begin{figure}[!t]
	\centering
	\includegraphics[width=\textwidth]{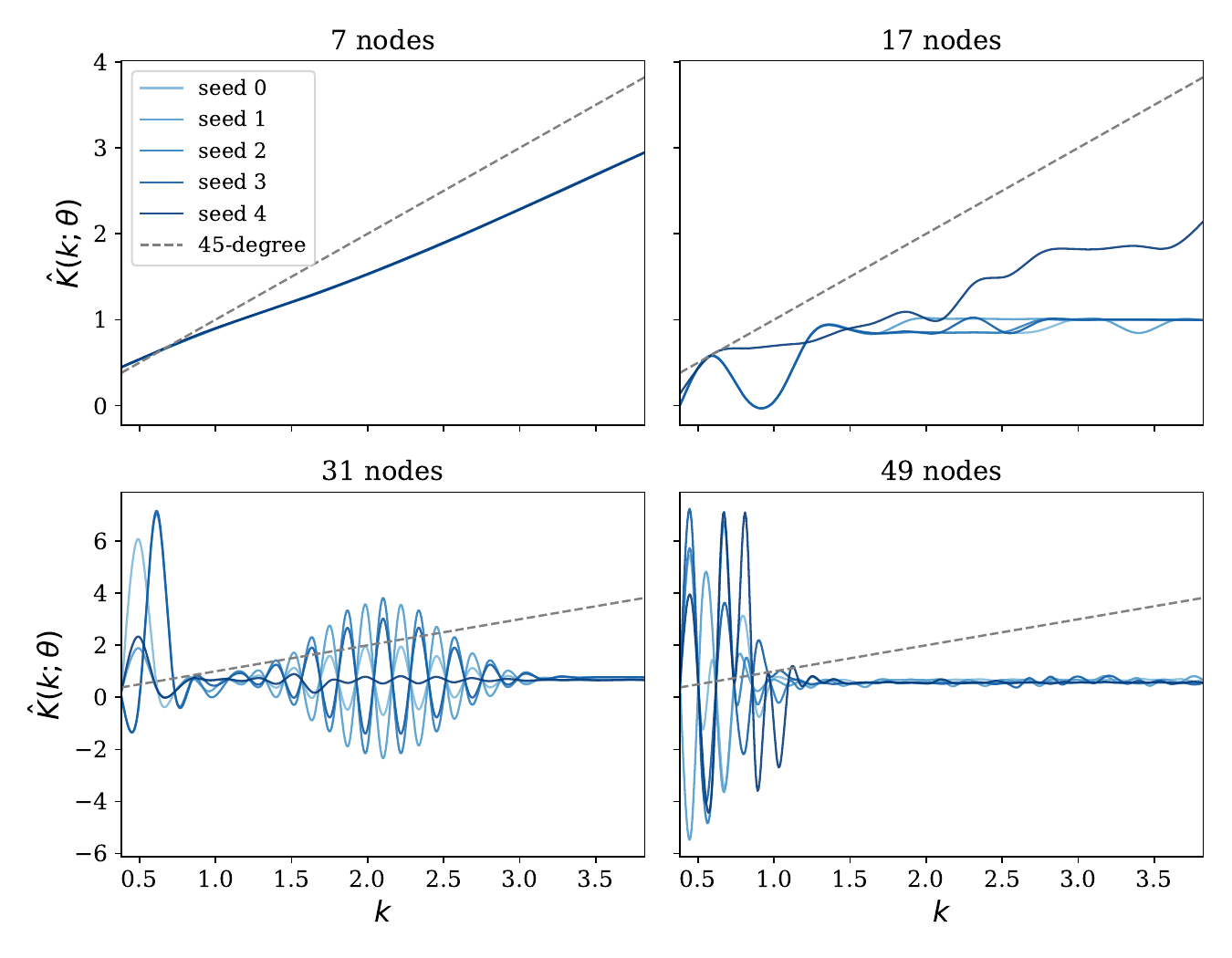}
	\caption{Cubic splines at $d = 0.1$, at $7$, $17$, $31$, and $49$ nodes, all five seeds. The policy oscillates, and the oscillation grows with the number of nodes. The dashed line is the $45$-degree line.}
	\label{fig:classical-spline}
\end{figure}

Figure~\ref{fig:classical-spline} shows the policies for five seeds
at $7$, $17$, $31$, and $49$ nodes. None of these policies is accurate.
The $7$-node spline is the most accurate of the four,
but still much less accurate than the neural network solution, measured by the
generalized Euler residual on the test grid. The other three are worse and exhibit oscillatory behavior. At $7$ nodes the policy is positive on the whole grid. With more nodes the policy oscillates, and the oscillation takes it below zero on some parts of the grid. In those regions the next period capital $k' = \hat{K}(k;\theta)$ is negative, and the marginal product of capital $f'(k') = \alpha (k')^{\alpha - 1}$, with $\alpha = 0.36$, is not defined. So the high-node (more flexible) splines fail in a stronger sense than inaccuracy. Where the policy is negative, the generalized Euler residual is not defined at all. It is worth reiterating that the policy started positive everywhere and stays positive at $7$ nodes, but the added flexibility of the higher-node splines breaks positivity rather than improving accuracy.

\paragraph{Regularization as a Remedy.} The failure shows up in the shape of the policy, and it has a classical remedy, regularization. The oscillation is a second derivative that swings from node to node, so we penalize curvature. We add to the loss \eqref{obj:loss} a Sobolev penalty on the second derivative of the policy function,
\begin{equation}
	\label{eq:sobolev}
	\min_\theta \; \Bigl\{ \mathcal{L}(\theta) \; + \; \mu \int \biggl( \frac{\partial^2 \hat{K}(k;\theta)}{\partial k^2} \biggr)^2 \, dk \Bigr\},
\end{equation}
with penalty strength $\mu \ge 0$.\footnote{For a cubic spline, this penalty is quadratic in the parameters $\theta$,
\begin{align*}
	\int \biggl( \frac{\partial^2 \hat{K}(k;\theta)}{\partial k^2} \biggr)^2 \, dk
	= \theta^\top \Omega\, \theta,
\end{align*}
for a fixed positive-semidefinite matrix $\Omega$.}
The extra term penalizes the policy's curvature. The penalty is zero for a straight line and large for a policy function that oscillates. It says nothing about the level or the slope of the policy, so those are still decided by the generalized Euler residual, and the penalty only limits the curvature of the policy.\footnote{We also tried a Tikhonov penalty $\mu\,\theta^\top \theta = \mu \sum_i \theta_i^2$ in place of the Sobolev term. This penalizes the level of the policy and shrinks it toward zero rather than damping its curvature. It did not help, because it does nothing to control the curvature that produces the oscillation.}

\begin{figure}[!t]
	\centering
	\includegraphics[width=\textwidth]{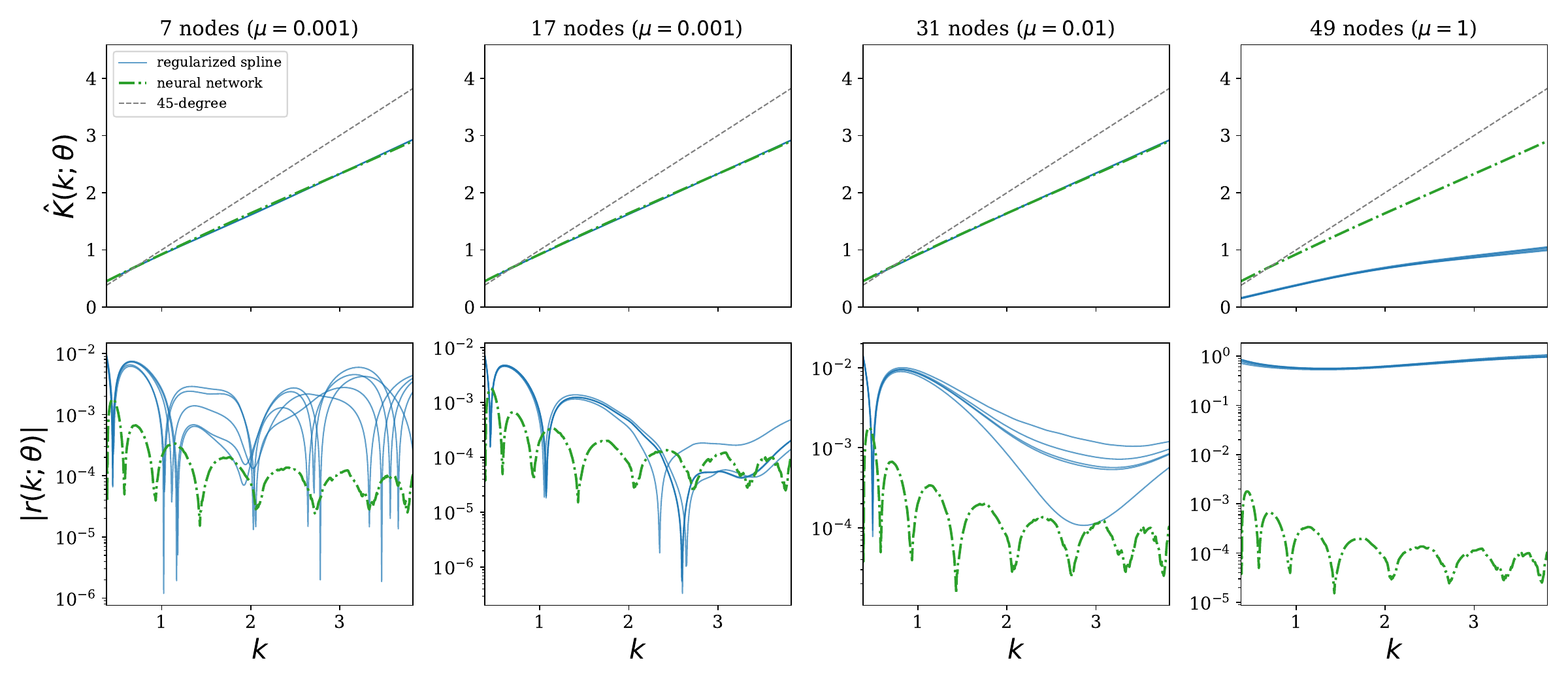}
	\caption{Cubic splines with Sobolev regularization at $d = 0.1$, at $7$, $17$, $31$, and $49$ nodes, all five seeds. At low node counts the regularized spline recovers the neural network solution, and the match degrades as the number of nodes grows. The dashed line is the $45$-degree line.}
	\label{fig:sobolev-spline}
\end{figure}

Figure~\ref{fig:sobolev-spline} shows the results with the Sobolev regularization. The top panels show the policies for five seeds in blue and the neural network solution in green. The bottom panels show the generalized Euler residuals of the regularized splines in blue and of the neural network solution in green. The regularization coefficient $\mu$ is chosen separately for each node count, which is why it differs across node counts. To choose $\mu$, we first keep only the penalties for which every seed keeps the capital policy function positive throughout training, so that the generalized Euler residual is defined at every step. Among those, we take the penalty that minimizes the generalized Euler residuals on a validation grid that has no overlap with the training grid.

The results in Figure~\ref{fig:sobolev-spline} establish two findings. First, the Sobolev regularization removes the oscillations that were present in Figure~\ref{fig:classical-spline}. Second, at $7$ and $17$ nodes, the regularized solutions are close to the neural network solution, and beyond $17$ nodes they become less accurate as the number of nodes grows. This is the trade-off between the penalty and the fit of the generalized Euler residual. With more parameters, a larger penalty $\mu$ is needed to keep the fit from oscillating, and a larger penalty pulls the solution toward a straight line. Since the true policy is curved, this costs accuracy.

\begin{figure}[!t]
	\centering
	\includegraphics[width=\textwidth]{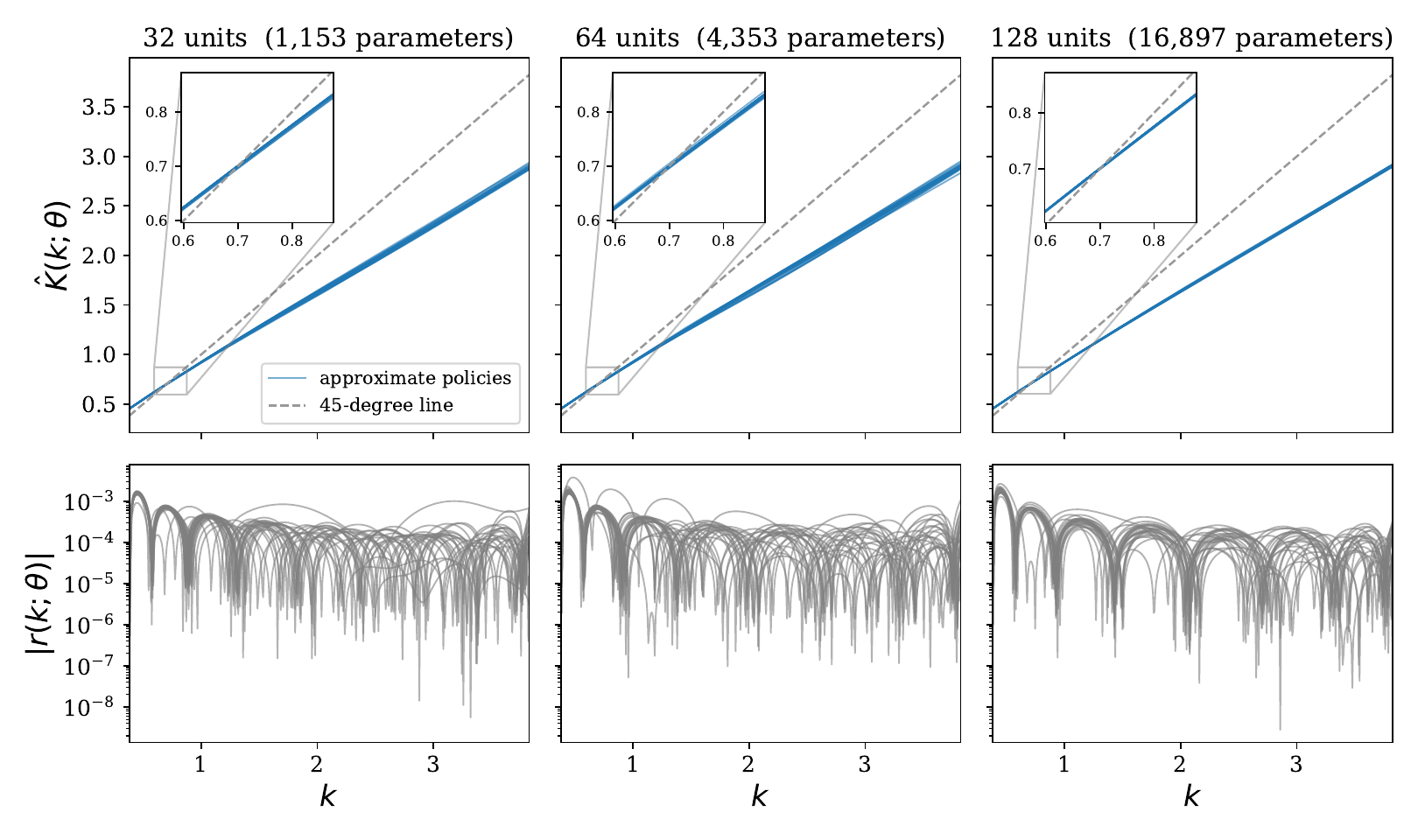}
	\caption{Neural networks at $d = 0.1$, with two hidden layers of $32$, $64$, and $128$ units each, all $25$ seeds. All $25$ seeds agree on the same policy at every width, and the accuracy does not change with the number of parameters. The dashed line is the $45$-degree line.}
	\label{fig:nn-width}
\end{figure}

Unlike the regularized spline, the neural network with more parameters does 
not produce a different policy function or lose accuracy. 
Figure~\ref{fig:nn-width} shows the results for neural networks with 
$32$ ($1{,}153$ parameters), $64$ ($4{,}353$ parameters), 
and $128$ ($16{,}897$ parameters) units in each of the two hidden layers. 
The top panels show the $25$ policies, one per seed, 
and the bottom panels the absolute value of their generalized Euler residuals 
on the test grid. All $25$ seeds converge to the same policy at every width, 
and across all widths and seeds the median generalized Euler residual 
stays between $1.2 \times 10^{-4}$ and $1.5 \times 10^{-4}$.

\paragraph{Why the Deep Neural Network Works.} The results of this section shed light on the third question, why the neural network succeeds at solving this problem. The spline fails by oscillating. A penalty that charges for oscillation fixes it, and the fixed spline recovers the network's policy. Therefore, a bias against oscillation is what makes the difference here. The network has that bias without being explicitly told to. The spline's penalty buys smoothness at the expense of accuracy as the number of nodes grows, whereas the network's accuracy does not change with its width (Figure~\ref{fig:nn-width}). The machine learning literature documents this property of networks trained by gradient methods, under the names \emph{spectral bias} and \emph{implicit regularization}. Low frequencies are learned first and high-frequency oscillation is resisted. For regression and classification problems see \citet{rahaman2019,xu2020}, and for differential-equation residuals, which are closer to our application, see \citet{wang2022pinn}. Our evidence is consistent with the same mechanism. The classical approximating families fail by oscillating, a bias against oscillation repairs them, and the network already has that bias.

\section{The Great Fish War Game: The Same Policy\texorpdfstring{\\}{ }Derivative, the Same Best-Response Fix}
\label{sec:fishwar}
In this section we show that the best-response gradient can be used to solve other dynamic games characterized by a GEE. We focus on a classic game, the great fish war of \citet{levhari1980}, and its dynamic Cournot-Nash solution. We choose this game for three reasons. First, the derivative of a policy appears in its GEE, as in the quasi-geometric problem. Second, with log utility the game has a closed-form solution, so convergence can be gauged exactly. Third, in the symmetric equilibrium it is the derivative of the same policy that appears, so the residual has the same structure as in the quasi-geometric problem.

\paragraph{The Model.} There is one stock of fish $x_t \geq 0$. If not consumed the stock grows as $x_{t+1} = x_t^{\alpha}$ with $0 < \alpha < 1$. Two countries, $i = 1, 2$, fish it. Each period country $i$ catches and eats $c_{i,t}$, gets utility $\log c_{i,t}$, and discounts the future by $\beta_i \in (0,1)$. What is left after both catches regrows,
\begin{equation}
	x_{t+1} = (x_t - c_{1,t} - c_{2,t})^{\alpha}.
\end{equation}
Each country maximizes its own discounted sum of utilities over an infinite horizon. The strategic structure is Cournot-Nash, that is, each country takes the other country's policy function as given and chooses its own. Policy functions depend on the current stock only, so a solution is a pair of policy functions $c_1(x)$ and $c_2(x)$, each a best response to the other. This is a Markov perfect equilibrium.

The equilibrium is characterized by one GEE per country. Let $j$ denote the rival of $i$, $y = x - c_i(x) - c_j(x)$ the stock left in the water, and $x' = y^{\alpha}$ tomorrow's stock. Then
\begin{equation}
	\frac{1}{c_i(x)} = \alpha \beta_i\, y^{\alpha - 1}\, \frac{1}{c_i(x')} \biggl(1 - \frac{\partial c_j(x')}{\partial x'}\biggr), \qquad i \in \{1, 2\}.
	\label{eq:gee-fish}
\end{equation}
The left-hand side is the marginal utility of a fish eaten today. The right-hand side is the value of leaving it in the water. It regrows at rate $\alpha y^{\alpha - 1}$, is discounted by $\beta_i$, and is eaten tomorrow at marginal utility $1/c_i(x')$. The factor $1 - \partial c_j(x')/\partial x'$ is the strategic term. A larger stock tomorrow invites a larger catch by the rival, and only the fraction that survives that response reaches country $i$. This term contains the derivative of an unknown policy, so \eqref{eq:gee-fish} is a functional equation in the pair $(c_1, c_2)$ and not an ordinary Euler equation. With log utility, the equilibrium is linear, $c_i(x) = \kappa_i x$, which gives a closed-form solution to test against.

\paragraph{Symmetric Equilibrium.} To make the mathematics of this problem match the quasi-geometric application, we focus on the symmetric case. Both countries share the same discount factor, $\beta_1 = \beta_2 = \beta$, and follow the same policy, $c_1(x) = c_2(x) = c(x)$. There is then a single unknown policy function, as in the quasi-geometric problem, so the comparison between the best-response gradient and the full gradient is not affected by the interaction between two neural networks. The stock left in the water is $y = x - 2 c(x)$, the two equations in \eqref{eq:gee-fish} collapse to one, and the GEE becomes
\begin{equation}
	\frac{1}{c(x)} = \alpha \beta\, y^{\alpha - 1}\, \frac{1}{c(x')} \biggl(1 - \frac{\partial c(x')}{\partial x'}\biggr), \qquad y = x - 2 c(x), \quad x' = y^{\alpha}.
	\label{eq:gee-fish-sym}
\end{equation}
The strategic term $1 - \partial c(x')/\partial x'$ is now the derivative of the same policy that appears in the GEE, exactly as $\partial K / \partial k'$ is in the quasi-geometric problem. This problem has a closed-form linear solution $c(x) = \kappa x$ with $\kappa = (1 - \alpha\beta)/(2 - \alpha\beta)$.

\paragraph{Approximate Solution.} We approximate the symmetric policy $c(x)$ with a neural network $\hat{c}(x;\theta)$ and apply the best-response gradient exactly as in Section~\ref{sec:gradients}. The network has two hidden layers of $128$ tanh units, and its input is normalized to $[-1, 1]$ as in the quasi-geometric case. The output is a sigmoid scaled by $x/2$, so the catch policy stays in $(0, x/2)$ and the stock left in the water $y = x - 2 \hat{c}(x;\theta)$ is positive, which keeps $x' = y^{\alpha}$ well defined. The output layer is initialized at zero, so every seed starts from the constant share $\hat{c}(x;\theta) = x/4$. Substituting $\hat{c}(\cdot\,;\theta)$ into \eqref{eq:gee-fish-sym} and dividing by the marginal utility gives the residual
\begin{equation}
	\label{eq:resid-fish}
	r(x;\theta) \equiv \alpha\beta\, y^{\alpha - 1}\, \frac{\hat{c}(x;\theta)}{\hat{c}(x';\theta)}\,\biggl(1 - \frac{\partial \hat{c}(x';\theta)}{\partial x'}\biggr) - 1, \qquad y = x - 2 \hat{c}(x;\theta), \quad x' = y^{\alpha},
\end{equation}
which equals zero at a solution. The best-response gradient holds the rival's marginal catch $\partial \hat{c}(x';\theta)/\partial x'$ fixed at its current value and does not differentiate it with respect to the parameters, while the full gradient does. The loss is the mean of $r(x;\theta)^2$ over the training grid, as in \eqref{obj:loss}.

\begin{figure}[!t]
	\centering
	\includegraphics[width=\textwidth]{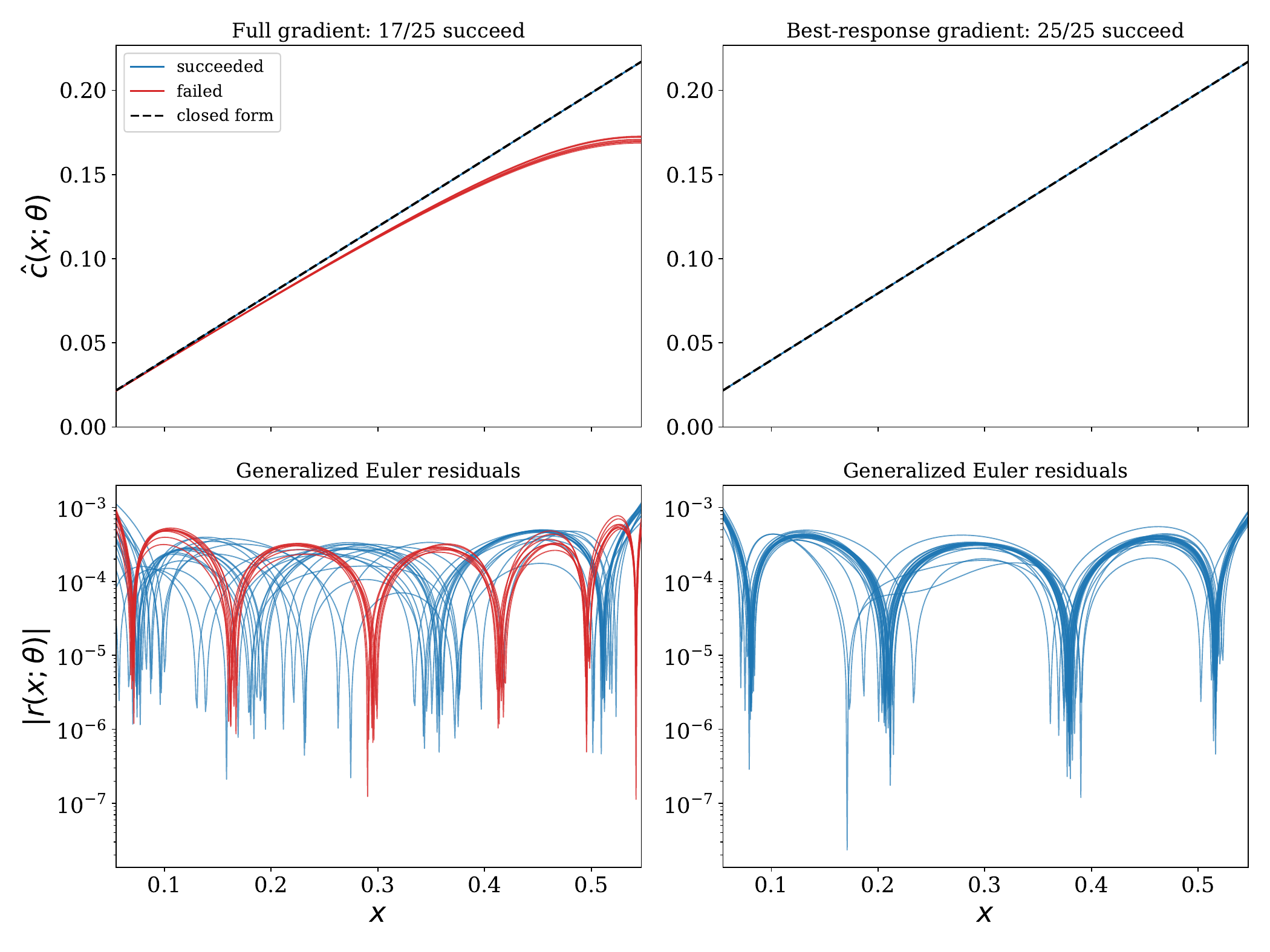}
	\caption{Best-response versus full gradient in the great fish war game. The full gradient yields silent failures, with low residuals and wrong policies.}
	\label{fig:fishwar}
\end{figure}

The setup follows the deterministic experiment of Section~\ref{sec:illustration}. The calibration is $\alpha = 0.36$ and $\beta = 0.95$. The training grid is $30$ equally spaced points on $[0.1\,\bar{x}, \bar{x}]$, where $\bar{x} = (\alpha\beta)^{\alpha/(1-\alpha)}$ is the steady state of the planner who runs both countries, and the equilibrium steady state lies below $\bar{x}$, so the grid contains the relevant state space. We train $25$ seeds with each gradient, the same seeds for both, using Adam with learning rate $10^{-3}$ decayed by a factor of $0.99$ every $100$ epochs, and stop when the loss falls below $10^{-7}$. After training, we evaluate the residual on a test set of $500$ equally spaced points of the same interval and compare each trained policy with the closed-form solution $c(x) = \kappa x$. Figure~\ref{fig:fishwar} shows the results.

\paragraph{Results.} The top row of Figure~\ref{fig:fishwar} shows the trained policies, one curve per seed, against the closed-form solution, and the bottom row the absolute value of the residual \eqref{eq:resid-fish} on the test grid. With the best-response gradient, all $25$ seeds recover the closed-form solution, with a median maximum relative error of $1.9 \times 10^{-4}$. With the full gradient $17$ of $25$ seeds recover it and $8$ converge to a single wrong policy that catches too little, at relative errors that rise from about $0.015$ at the lower bound of the grid to about $0.21$ at the upper bound. The failures are silent in the same sense as in Figure~\ref{fig:full-vs-br}. Every seed drives the loss below $10^{-7}$, and the residuals of the failed policies on the test grid are indistinguishable from those of the correct ones.

\paragraph{Grid Dependence of the Full Gradient.} The success of the full gradient in this example depends on the grid for $x$. Appendix~\ref{app:fishwar-grid} repeats the experiment with the grid upper bound set to $0.3$, $0.5$, $0.7$, and $0.9$ in place of $\bar{x} = 0.547$. The full gradient recovers the closed-form solution for all $25$ seeds only at $0.9$, and its success rate is not monotone in the upper bound. The best-response gradient recovers the closed-form solution for all $25$ seeds at every upper bound. The full gradient is therefore reliable only on the right grid, and the residuals on the test grid do not reveal when the grid is the wrong one.

\paragraph{What the Fish War Game Establishes.} The best-response gradient recovers the closed-form solution of the fish war game for every seed and on every grid. This makes us confident that the best-response gradient can be used in other dynamic games whose Markov perfect equilibrium is characterized by a GEE that contains the derivative of a policy.

\section{Conclusion}
\label{sec:conclusion}
The optimal growth model with quasi-geometric discounting has resisted reliable computation for a quarter century. The difficulty is that the GEE, which characterizes a differentiable Markov perfect equilibrium, contains the derivative of the policy evaluated at its own output, the future self's marginal propensity to invest.

We make two contributions. First, the best-response gradient holds this term fixed when minimizing the GEE residuals. The full gradient differentiates through it and often converges to wrong policies whose residuals are as small as those of the correct one. The best-response gradient recovers the closed-form solution where one exists and converges to a single policy where none does. Second, deep neural networks are essential. Polynomials and splines oscillate as they become more flexible, and their accuracy deteriorates. Neural networks do not, owing to their spectral bias. This sheds light on why previous methods, which relied on the classical families, have failed.

The same holds in the great fish war game of \citet{levhari1980}, whose equilibrium condition contains the same policy derivative. We conjecture that it holds in any dynamic game whose equilibrium is characterized by a GEE.

\appendix
\counterwithin{table}{section}
\counterwithin{figure}{section}
\section*{Appendix}

\noindent Appendix~\ref{app:reliability} varies the number of grid points, compares the best-response and full gradients for different activation functions, and shows how the reliability of the best-response gradient changes with the width of the network. Appendix~\ref{app:stochastic-robustness} repeats the stochastic experiments at two other levels of the shock and for two other levels of present bias, $\beta = 0.75$ and $\beta = 0.25$. Appendix~\ref{app:deterministic} reports the deterministic case with partial depreciation, the case used in Section~\ref{sec:families}. Appendix~\ref{app:classical-poly} shows the results for ordinary and Chebyshev polynomials. Appendix~\ref{app:fishwar-grid} shows how the results for the fish war game depend on the grid.

\section{Deterministic Model with Full Depreciation}
\label{app:reliability}
This appendix shows three robustness checks on the grid $[0.1\bar{k}, \bar{k}]$, in the deterministic model with full depreciation, $d = 1$, of Section~\ref{sec:illustration}. The first varies the number of grid points. The second varies the activation function for both gradients. The third is a case in which the best-response gradient fails for some seeds, and what happens as the network grows.

\begin{figure}[H]
	\centering
	\includegraphics[width=0.9\textwidth]{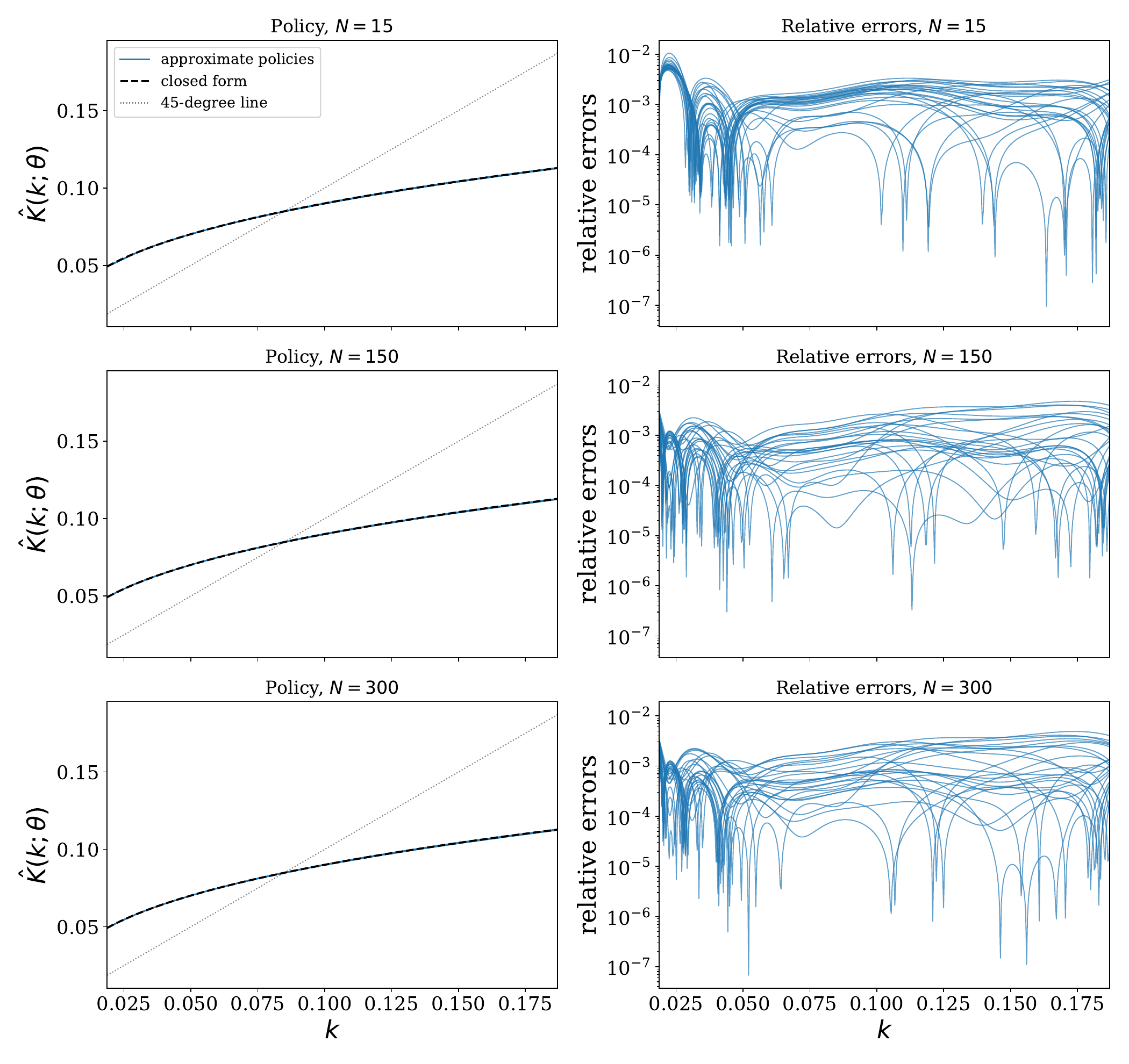}
	\caption{The deterministic case with full depreciation, $d = 1$, for training grids of $N = 15$, $150$, and $300$ points. The right panel shows the relative error against the closed-form solution.}
	\label{fig:grid-size}
\end{figure}

\paragraph{Grid Size.} The experiment of Figure~\ref{fig:full-vs-br} uses a training grid of $30$ points. Figure~\ref{fig:grid-size} repeats it with the best-response gradient for training grids of $N = 15$, $150$, and $300$ equally spaced points on the same interval. Everything else is unchanged, including the test grid of $500$ points. The relative errors fall as the grid is refined from $N = 15$ to $N = 150$ and stay at the same level for $N = 300$. The accuracy of the best-response gradient does not deteriorate as the grid is refined, in contrast to the earlier methods discussed in Section~\ref{sec:gee}, and in line with what approximation theory predicts.

\paragraph{Activation.} Figure~\ref{fig:full-vs-br} uses tanh hidden units. Table~\ref{tab:activation} repeats that experiment, with $\beta = 0.5$ and width $128$, replacing tanh with sigmoid and SiLU in the hidden layers. The output layer stays softplus. The policy enters the residual through its derivative, and a kink in the activation makes that derivative discontinuous, which rules out ReLU. The table reports the success rate of each gradient for every activation. The results show that the success of the best-response gradient does not depend on the activation. It succeeds for all $25$ seeds in every column. The full gradient succeeds for $13$ seeds with tanh and for none with the other two, so tanh is its most favorable case.

\begin{table}[H]
	\centering
	\begin{tabular}{lccc}
		\toprule
		Hidden activation & tanh & sigmoid & SiLU \\
		\midrule
		Best-response gradient & $25/25$ & $25/25$ & $25/25$ \\
		Full gradient          & $13/25$ & $0/25$ & $0/25$ \\
		\bottomrule
	\end{tabular}
	\caption{Success rate of the two gradients at $d = 1$ and $\beta = 0.5$, width $128$, by hidden activation. A seed succeeds if the maximum relative error of its policy against the closed form on the test grid is below $5$ percent.}
	\label{tab:activation}
\end{table}

\paragraph{Network Width.} The setting is the deterministic model with full depreciation, $d = 1$, of Section~\ref{sec:illustration}, with a weaker present bias, $\beta = 0.75$ in place of $0.5$. The closed-form solution \eqref{eq:closedform} remains available, so every trained policy can be checked against the truth. Everything else is as in the experiment of Figure~\ref{fig:full-vs-br}. We use the same grid of $30$ points, the same initialization, the same optimizer and stopping rule, and the same $25$ seeds. We vary the width of the two hidden layers over $32$, $64$, $128$, and $256$ units, from $1{,}153$ to $66{,}561$ parameters. A seed succeeds if the maximum relative error of its policy against the closed-form solution on the test grid is below $5$ percent.

\begin{table}[H]
	\centering
	\begin{tabular}{lcccc}
		\toprule
		Hidden width & $32$ & $64$ & $128$ & $256$ \\
		Number of parameters & $1{,}153$ & $4{,}353$ & $16{,}897$ & $66{,}561$ \\
		\midrule
		Best-response gradient & $17/25$ & $24/25$ & $24/25$ & $25/25$ \\
		\bottomrule
	\end{tabular}
	\caption{Success rate of the best-response gradient at $d = 1$ and $\beta = 0.75$, by hidden width. A seed succeeds if the maximum relative error of its policy against the closed form on the test grid is below $5$ percent.}
	\label{tab:reliability}
\end{table}

Table~\ref{tab:reliability} reports the success rate of the best-response gradient. It becomes more reliable as the network grows, from $17$ of $25$ seeds at width $32$ to $25$ of $25$ at width $256$.

The failures are silent in the sense of Figure~\ref{fig:full-vs-br}. Every seed in the table, successful or not, drives the training loss to within a factor of three of the $10^{-7}$ tolerance, and the generalized Euler residuals of the failed policies on the test grid are indistinguishable from those of the correct ones.

\section{Stochastic Model with Full and Partial Depreciation}
\label{app:stochastic-robustness}
\begin{figure}[H]
	\centering
	\includegraphics[width=0.85\textwidth]{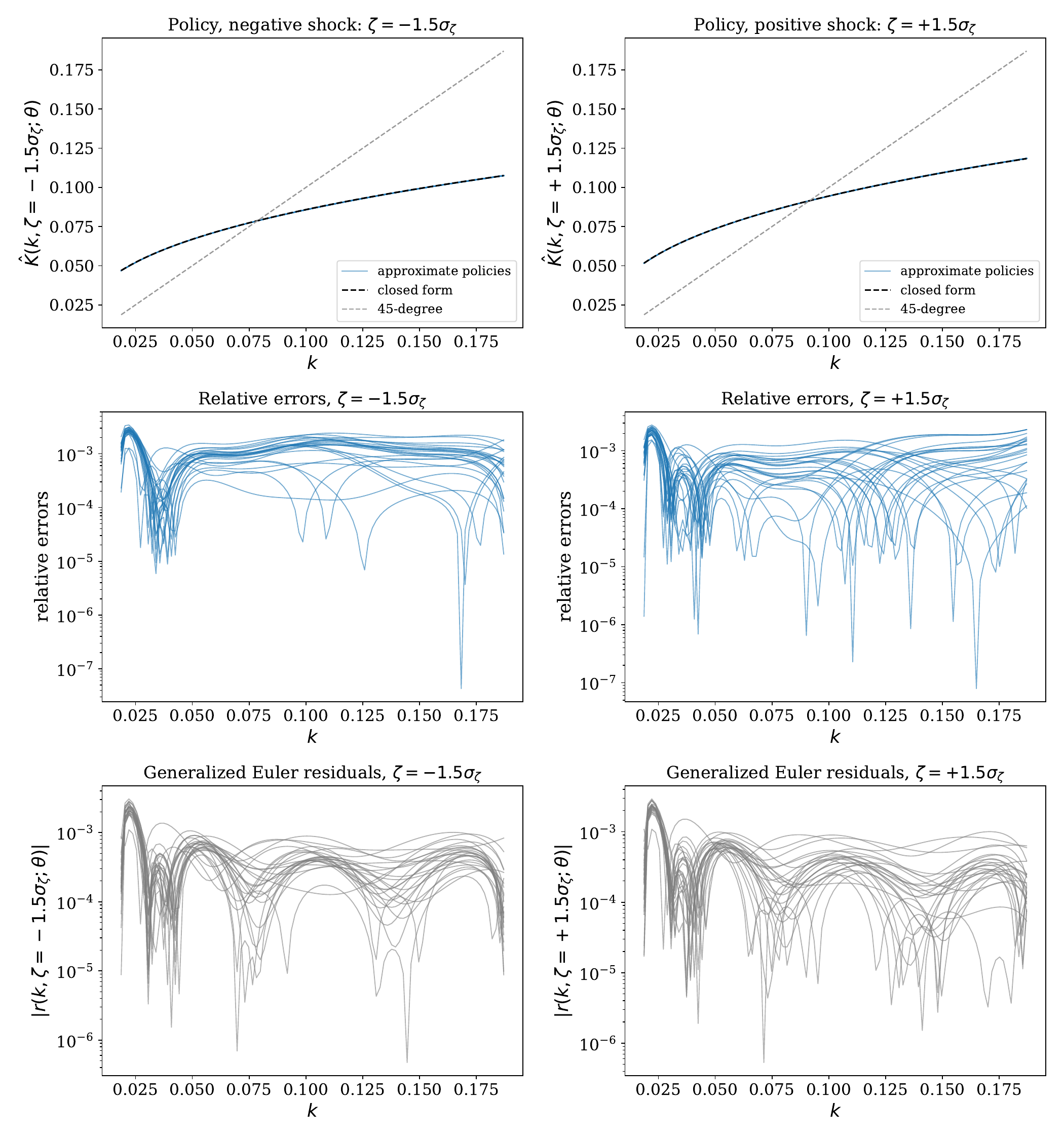}
	\caption{The stochastic case with full depreciation, $d = 1$, at the baseline present bias $\beta = 0.5$ and $\zeta = \pm 1.5\sigma_\zeta$. All $25$ seeds recover the closed-form solution \eqref{eq:closedform-stoch} with a very high accuracy for both shock levels.}
	\label{fig:stoch-d1-pm}
\end{figure}

This appendix reports additional results for the stochastic model. We begin with full depreciation, $d = 1$. Figure~\ref{fig:stoch-d1-pm} repeats the experiment of Figure~\ref{fig:stoch-d1-band} at two other levels of the shock, $\zeta = \pm 1.5\sigma_\zeta$, with the baseline present bias, $\beta = 0.5$. Across both shock levels, all seeds, and all test points, the relative errors stay below $3.5 \times 10^{-3}$.

\begin{figure}[H]
	\centering
	\includegraphics[width=\textwidth]{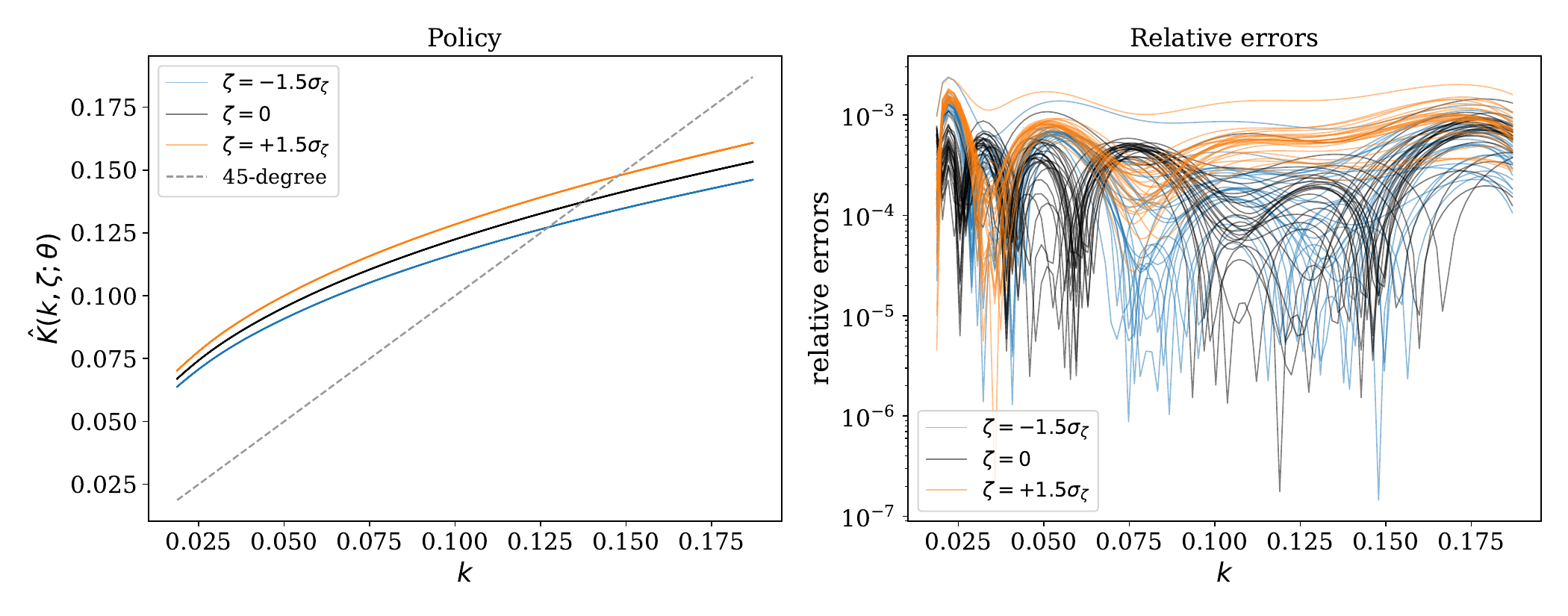}
	\caption{The stochastic case with $d = 1$ and $\beta = 0.75$, at three levels of the shock, $\zeta \in \{-1.5\sigma_\zeta, 0, 1.5\sigma_\zeta\}$. All $25$ seeds recover the closed-form solution \eqref{eq:closedform-stoch} at every shock level. The right panel shows the relative error against the closed-form solution.}
	\label{fig:rob-d1-b075}
\end{figure}

\begin{figure}[H]
	\centering
	\includegraphics[width=\textwidth]{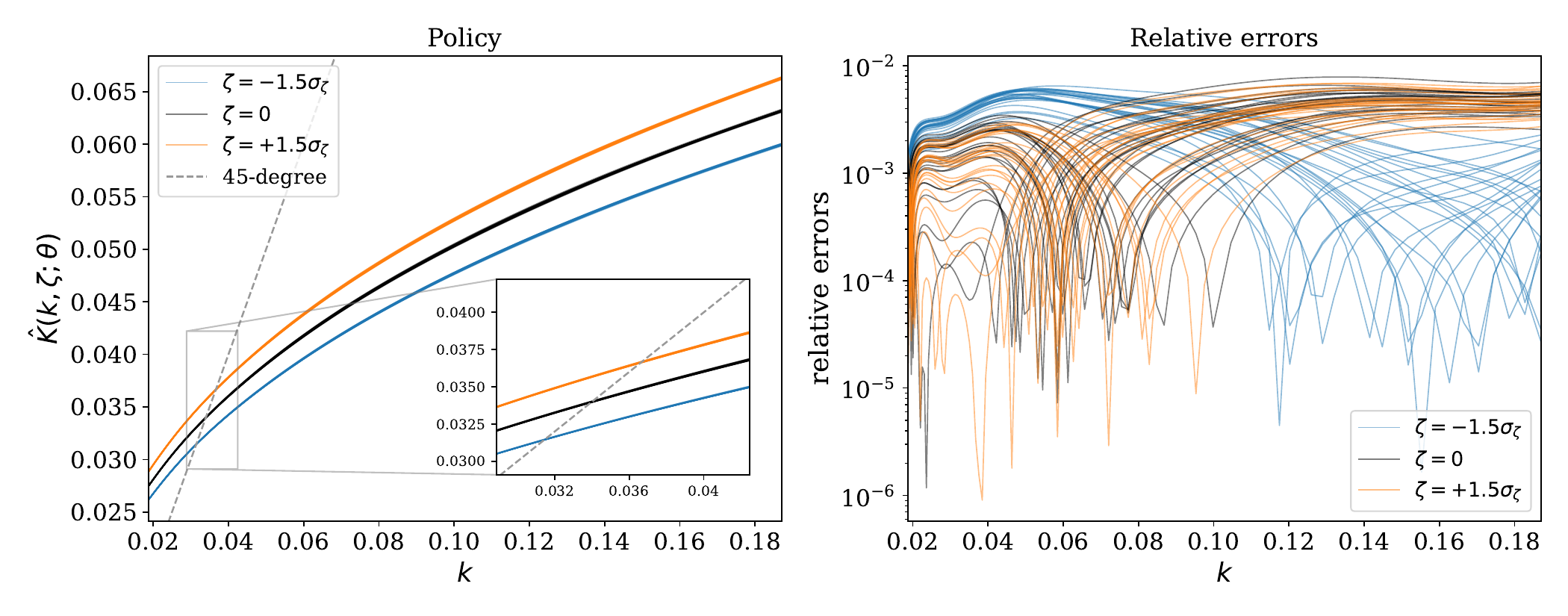}
	\caption{The stochastic case with $d = 1$ and $\beta = 0.25$, at three levels of the shock, $\zeta \in \{-1.5\sigma_\zeta, 0, 1.5\sigma_\zeta\}$. All $25$ seeds recover the closed-form solution \eqref{eq:closedform-stoch} at every shock level. The right panel shows the relative error against the closed-form solution.}
	\label{fig:rob-d1-b025}
\end{figure}

We then repeat the experiment for two other levels of the present-bias parameter, $\beta = 0.75$ and $\beta = 0.25$. For $\beta = 0.25$ the fixed point of the capital policy lies near the lower bound of the state space, so capital is sampled log-spaced. Figures~\ref{fig:rob-d1-b075} and~\ref{fig:rob-d1-b025} show the results. All $25$ seeds recover the closed-form solution at both present-bias levels. Across all seeds, shock levels, and test points, the relative errors stay below $2.4 \times 10^{-3}$ for $\beta = 0.75$ and below $7.9 \times 10^{-3}$ for $\beta = 0.25$.

\begin{figure}[H]
	\centering
	\includegraphics[width=\textwidth]{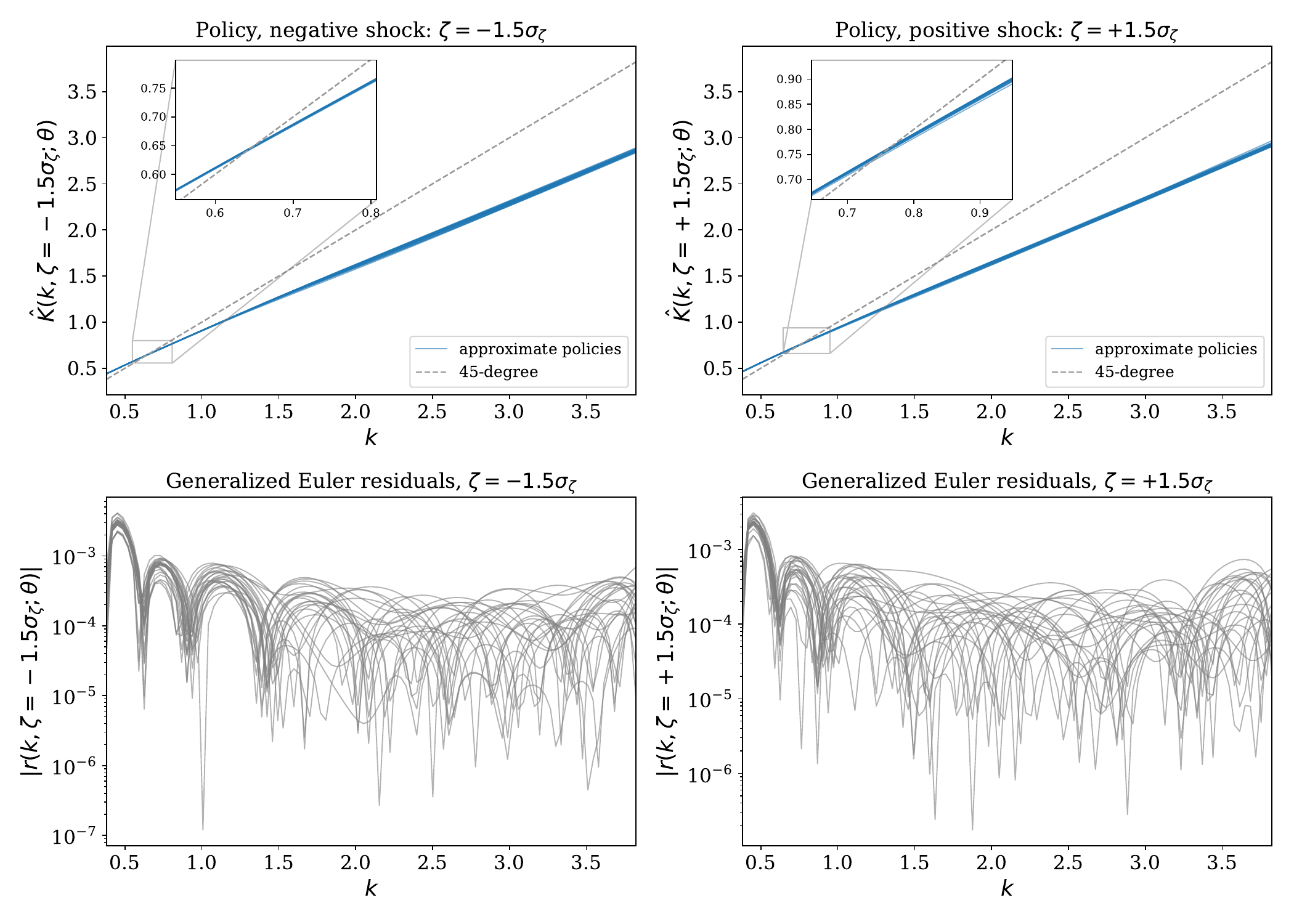}
	\caption{The stochastic case with partial depreciation, $d = 0.1$, at the baseline present bias $\beta = 0.5$ and $\zeta = \pm 1.5\sigma_\zeta$. All $25$ seeds agree on the same policy for both shock levels.}
	\label{fig:stoch-d01-pm}
\end{figure}

We now turn to partial depreciation, $d = 0.1$. Since there is no closed-form solution in this case, we report the absolute value of the generalized Euler residuals in place of relative errors. Figure~\ref{fig:stoch-d01-pm} repeats the experiment of Figure~\ref{fig:stoch-d01-band} at two other levels of the shock, $\zeta = \pm 1.5\sigma_\zeta$, with the baseline present bias, $\beta = 0.5$. All $25$ seeds converge to the same policy at both shock levels, and the generalized Euler residuals are in the same range as in the full depreciation case.

\begin{figure}[H]
	\centering
	\includegraphics[width=\textwidth]{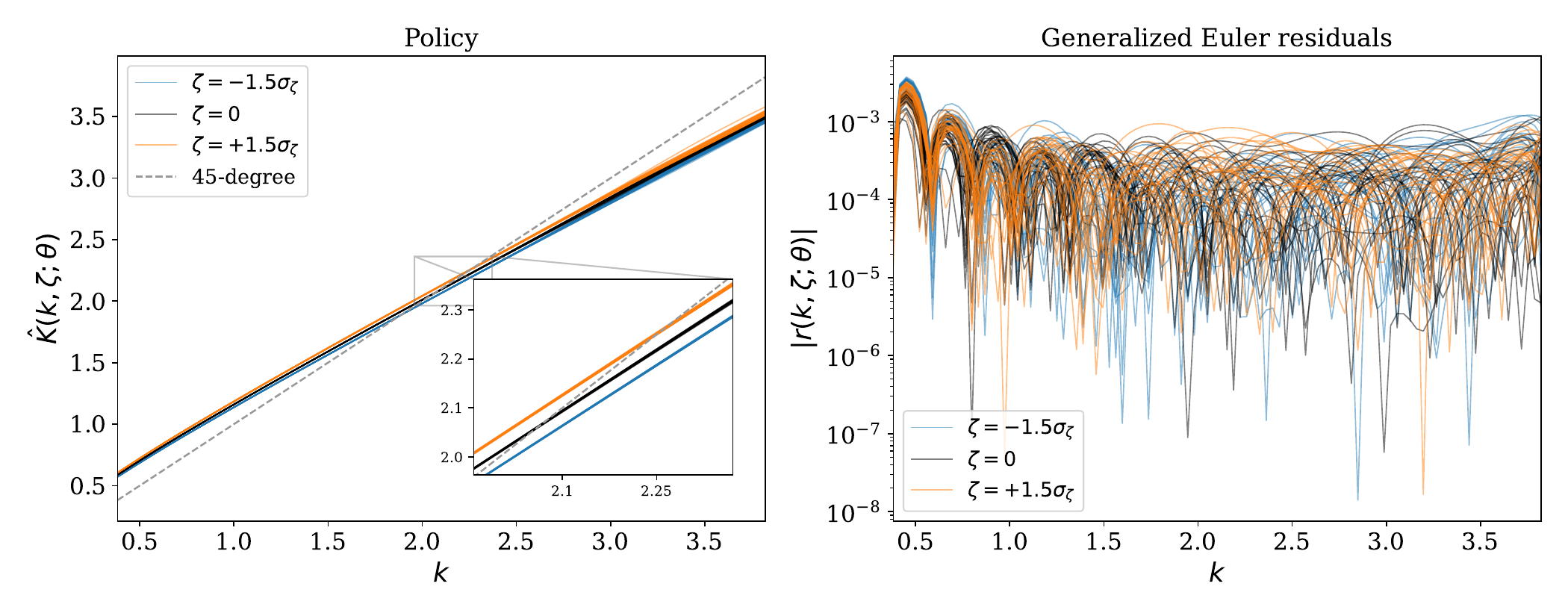}
	\caption{The stochastic case with $d = 0.1$ and $\beta = 0.75$, at three levels of the shock, $\zeta \in \{-1.5\sigma_\zeta, 0, 1.5\sigma_\zeta\}$. All $25$ seeds converge to the same policy at every shock level. The right panel shows the absolute value of the generalized Euler residuals.}
	\label{fig:rob-d01-b075}
\end{figure}

\begin{figure}[H]
	\centering
	\includegraphics[width=\textwidth]{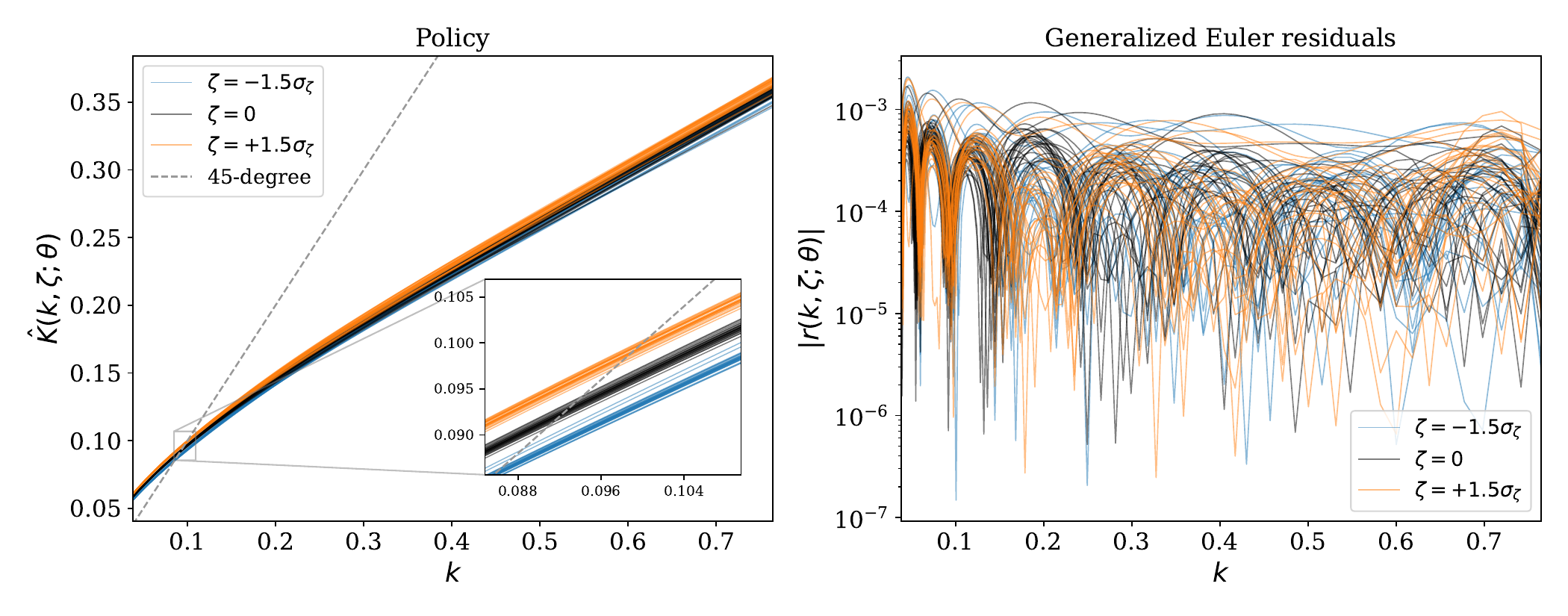}
	\caption{The stochastic case with $d = 0.1$ and $\beta = 0.25$, at three levels of the shock, $\zeta \in \{-1.5\sigma_\zeta, 0, 1.5\sigma_\zeta\}$. All $25$ seeds converge to the same policy at every shock level. The right panel shows the absolute value of the generalized Euler residuals.}
	\label{fig:rob-d01-b025}
\end{figure}

We then repeat the experiment for two other levels of the present-bias parameter, $\beta = 0.75$ and $\beta = 0.25$. For $\beta = 0.25$ and $d = 0.1$ the fixed point of the capital policy lies far below those of the other experiments, so this experiment uses its own capital interval, $[0.01\,\bar{k}, 0.2\,\bar{k}]$, sampled log-spaced. Everything else is unchanged. Figures~\ref{fig:rob-d01-b075} and~\ref{fig:rob-d01-b025} show the results at three levels of the shock, $\zeta \in \{-1.5\sigma_\zeta, 0, 1.5\sigma_\zeta\}$. Across both present-bias levels, all $25$ seeds converge to the same policy. The median of the generalized Euler residuals is $2.1 \times 10^{-4}$ for $\beta = 0.75$ and $2.5 \times 10^{-4}$ for $\beta = 0.25$, the same order as in the full depreciation case. Across all seeds, shock levels, and test points, the residuals stay below $3.8 \times 10^{-3}$ for $\beta = 0.75$ and below $2.1 \times 10^{-3}$ for $\beta = 0.25$. For $\beta = 0.25$ the seeds agree to within a few percent over the whole test grid.

\section{Deterministic Model with Partial Depreciation}
\label{app:deterministic}
\begin{figure}[H]
	\centering
	\includegraphics[width=\textwidth]{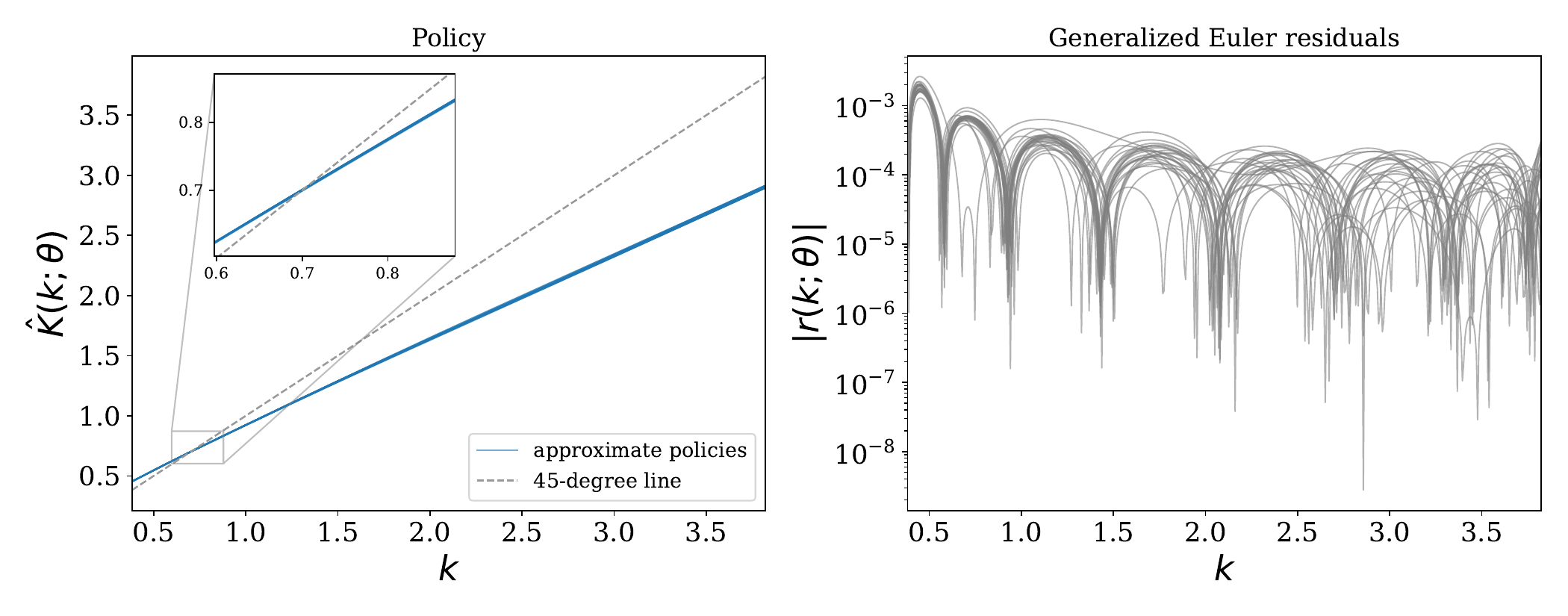}
	\caption{The deterministic case with partial depreciation, $d = 0.1$. All $25$ seeds agree on the same policy.}
	\label{fig:det-d01}
\end{figure}

This appendix reports the deterministic case with partial depreciation, $d = 0.1$, which is the case used in Section~\ref{sec:families}. Everything is the same as in the deterministic experiment of Section~\ref{sec:illustration}, only the depreciation rate changes, and we report the best-response gradient only. Since there is no closed-form solution in this case, we report the absolute value of the generalized Euler residuals in place of relative errors. Figure~\ref{fig:det-d01} shows the results. All $25$ seeds converge to the same policy, and the median of the generalized Euler residuals on the test grid is $1.2 \times 10^{-4}$. Across all seeds and all test points the residuals stay below $2.7 \times 10^{-3}$, the same range as in the full depreciation case of Figure~\ref{fig:full-vs-br}.

\section{Ordinary and Chebyshev Polynomials}
\label{app:classical-poly}
This appendix shows the results for two polynomial families, ordinary and Chebyshev. Both use the same $[-1, 1]$ normalization of the state as the network and the spline, so they differ only in the basis. An ordinary polynomial of degree $n$ is
\begin{equation}
	\label{eq:monomial}
	\hat{K}(k;\theta) = \sum_{i=0}^{n} \theta_i\, x^i, \qquad
	x = \frac{2(k - 0.1\bar{k})}{\bar{k} - 0.1\bar{k}} - 1,
\end{equation}
with $n+1$ parameters. A Chebyshev polynomial of degree $n$ replaces the powers in \eqref{eq:monomial} with the Chebyshev basis of the first kind, $T_0(x) = 1$, $T_1(x) = x$, and $T_{j+1}(x) = 2x\,T_j(x) - T_{j-1}(x)$, evaluated at the same $x$. It has $n+1$ parameters and spans the same functions as the ordinary polynomial of the same degree. For both families we report degrees $3$, $13$, $21$, and $45$.

\begin{figure}[H]
	\centering
	\includegraphics[width=\textwidth]{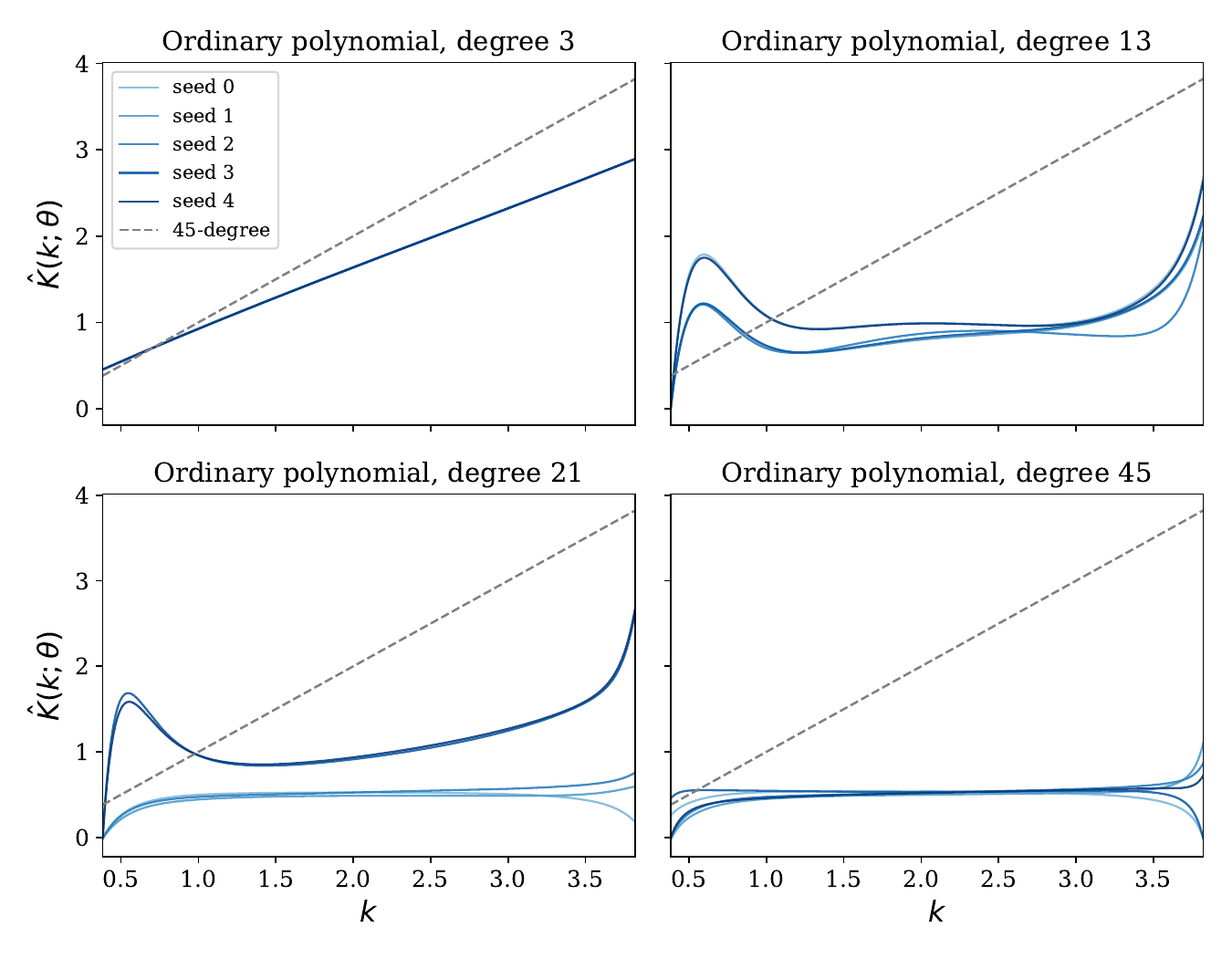}
	\caption{Ordinary polynomial policies at degrees $3$, $13$, $21$, and $45$, five seeds each, deterministic case with $d = 0.1$.}
	\label{fig:classical-monomial}
\end{figure}

\begin{figure}[H]
	\centering
	\includegraphics[width=\textwidth]{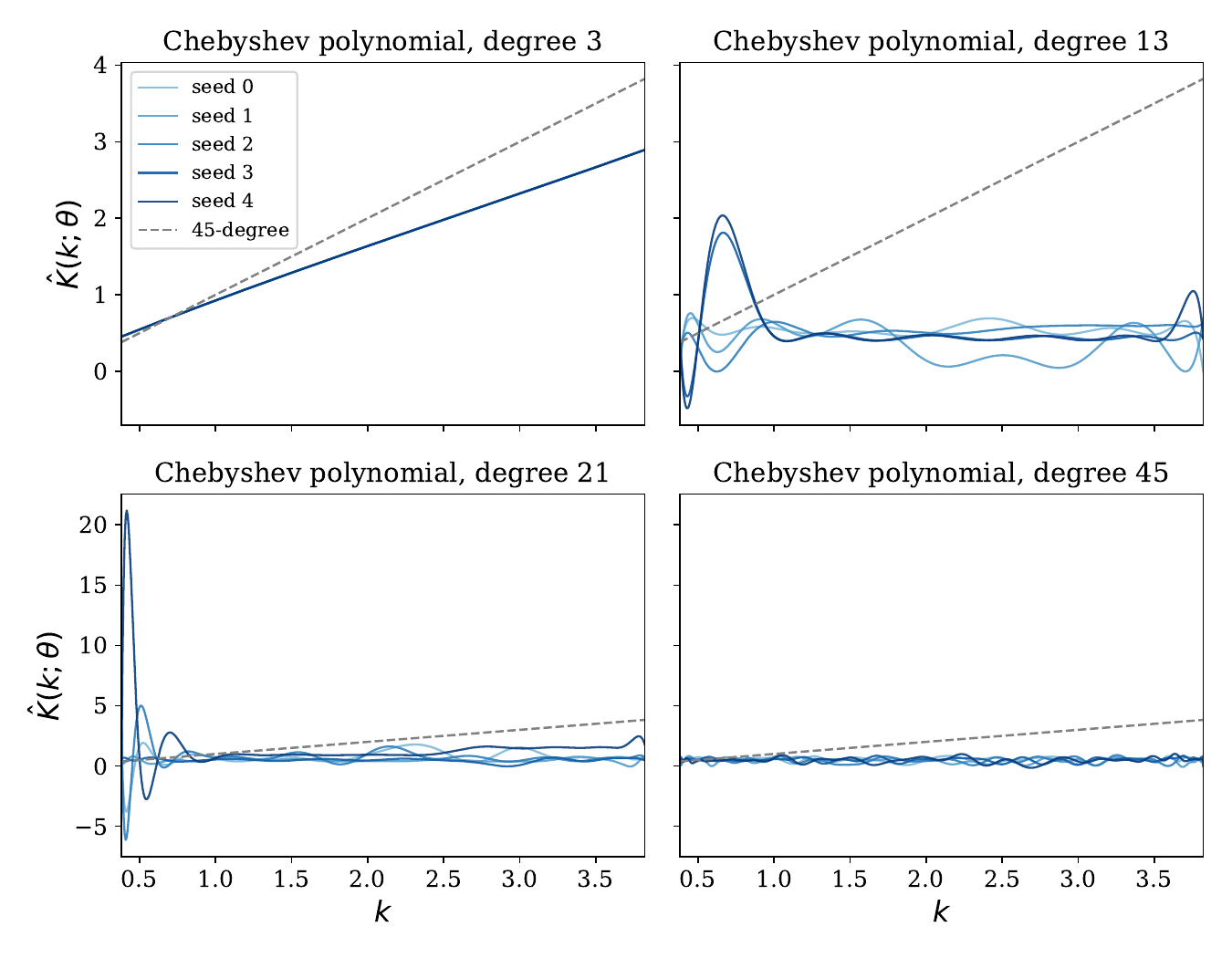}
	\caption{Chebyshev polynomial policies at degrees $3$, $13$, $21$, and $45$, five seeds each, deterministic case with $d = 0.1$.}
	\label{fig:classical-chebyshev}
\end{figure}

Figures~\ref{fig:classical-monomial} and~\ref{fig:classical-chebyshev} show the fitted policies for five seeds at each degree, without any regularization. At degree $3$ both families give a reasonable fit, but even here they are not as accurate as the neural network, measured by the generalized Euler residuals on the test grid. As the degree grows the policies oscillate and become negative, similar to the higher-node splines in Section~\ref{sec:families}.

\section{Grid Dependence in the Fish War Game}
\label{app:fishwar-grid}
This appendix shows how the results for the fish war game depend on the grid. Table~\ref{tab:fishwar-grid} repeats the experiment of Section~\ref{sec:fishwar} with the grid upper bound set to $0.3$, $0.5$, $0.7$, and $0.9$, keeping the lower bound at $0.1\,\bar{x}$ and everything else unchanged. The column at $\bar{x}$ is the experiment of Figure~\ref{fig:fishwar}. The best-response gradient recovers the closed-form solution for all $25$ seeds at every upper bound. The full gradient cannot fully recover the closed-form solution at any upper bound below $0.9$, and recovers it for all $25$ seeds at $0.9$. Unlike the deterministic model of Section~\ref{sec:illustration}, where both gradients depend on the grid, here only the full gradient does.

\begin{table}[H]
	\centering
	\begin{tabular}{lccccc}
		\toprule
		Upper bound & $0.3$ & $0.5$ & $\bar{x}$ & $0.7$ & $0.9$ \\
		\midrule
		Best-response gradient & $25/25$ & $25/25$ & $25/25$ & $25/25$ & $25/25$ \\
		Full gradient & $16/25$ & $16/25$ & $17/25$ & $7/25$ & $25/25$ \\
		\bottomrule
	\end{tabular}
	\caption{Success rate of the best-response and full gradients in the fish war game, by grid upper bound. The grid lower bound is $0.1\,\bar{x}$ throughout, and $\bar{x} = 0.547$ is the upper bound used in Figure~\ref{fig:fishwar}. A seed succeeds if the maximum relative error of its catch policy against the closed form on the test grid is below $5$ percent.}
	\label{tab:fishwar-grid}
\end{table}

\bibliographystyle{plainnat}
\bibliography{refs}

\begin{thebibliography}{40}
\providecommand{\natexlab}[1]{#1}
\providecommand{\url}[1]{\texttt{#1}}
\expandafter\ifx\csname urlstyle\endcsname\relax
  \providecommand{\doi}[1]{doi: #1}\else
  \providecommand{\doi}{doi: \begingroup \urlstyle{rm}\Url}\fi

\bibitem[Achdou et~al.(2026)Achdou, Brumm, and Frank]{achdou2026olg}
Yves Achdou, Johannes Brumm, and Lukas Frank.
\newblock Mastering stochastic {OLG} models in continuous time.
\newblock arXiv preprint 2608.11134, 2026.

\bibitem[Adenbaum et~al.(2024)Adenbaum, Babalievsky, and
  Jungerman]{adenbaum2024learning}
Jacob Adenbaum, Fil Babalievsky, and William Jungerman.
\newblock Learning on the job.
\newblock Working paper, 2024.

\bibitem[Azinovic and {\v{Z}}emli{\v{c}}ka(2023)]{azinovic2023economics}
Marlon Azinovic and Jan {\v{Z}}emli{\v{c}}ka.
\newblock Economics-inspired neural networks with stabilizing homotopies.
\newblock \emph{arXiv preprint arXiv:2303.14802}, 2023.

\bibitem[Azinovic et~al.(2022)Azinovic, Gaegauf, and
  Scheidegger]{azinovic2022deep}
Marlon Azinovic, Luca Gaegauf, and Simon Scheidegger.
\newblock Deep equilibrium nets.
\newblock \emph{International Economic Review}, 63\penalty0 (4):\penalty0
  1471--1525, 2022.

\bibitem[Balbus et~al.(2015)Balbus, Reffett, and Wo{\'z}ny]{balbus2015}
{\L}ukasz Balbus, Kevin Reffett, and {\L}ukasz Wo{\'z}ny.
\newblock Time consistent {M}arkov policies in dynamic economies with
  quasi-hyperbolic consumers.
\newblock \emph{International Journal of Game Theory}, 44\penalty0
  (1):\penalty0 83--112, 2015.

\bibitem[Balbus et~al.(2018)Balbus, Reffett, and Wo{\'z}ny]{balbus2018}
{\L}ukasz Balbus, Kevin Reffett, and {\L}ukasz Wo{\'z}ny.
\newblock On uniqueness of time-consistent {M}arkov policies for
  quasi-hyperbolic consumers under uncertainty.
\newblock \emph{Journal of Economic Theory}, 176:\penalty0 293--310, 2018.

\bibitem[Balbus et~al.(2022)Balbus, Reffett, and Wo{\'z}ny]{balbus2022}
{\L}ukasz Balbus, Kevin Reffett, and {\L}ukasz Wo{\'z}ny.
\newblock Time consistent equilibria in dynamic models with recursive payoffs
  and behavioral discounting.
\newblock \emph{Journal of Economic Theory}, 204:\penalty0 105493, 2022.

\bibitem[Cao and Werning(2018)]{caowerning2018}
Dan Cao and Iv{\'a}n Werning.
\newblock Saving and dissaving with hyperbolic discounting.
\newblock \emph{Econometrica}, 86\penalty0 (3):\penalty0 805--857, 2018.

\bibitem[Chatterjee and Eyigungor(2016)]{chatterjee2016}
Satyajit Chatterjee and Burcu Eyigungor.
\newblock Continuous {M}arkov equilibria with quasi-geometric discounting.
\newblock \emph{Journal of Economic Theory}, 163:\penalty0 467--494, 2016.

\bibitem[Ebrahimi~Kahou et~al.(2021)Ebrahimi~Kahou, Fern{\'a}ndez-Villaverde,
  Perla, and Sood]{kahou2021exploiting}
Mahdi Ebrahimi~Kahou, Jes{\'u}s Fern{\'a}ndez-Villaverde, Jesse Perla, and
  Arnav Sood.
\newblock Exploiting symmetry in high-dimensional dynamic programming.
\newblock Working Paper 28981, National Bureau of Economic Research, 2021.

\bibitem[Ebrahimi~Kahou et~al.(2024)Ebrahimi~Kahou, Fern{\'a}ndez-Villaverde,
  Gomez-Cardona, Perla, and Rosa]{kahou2024spooky}
Mahdi Ebrahimi~Kahou, Jes{\'u}s Fern{\'a}ndez-Villaverde, Sebasti{\'a}n
  Gomez-Cardona, Jesse Perla, and Jan Rosa.
\newblock Spooky boundaries at a distance: Inductive bias, dynamic models, and
  behavioral macro.
\newblock Working Paper 32850, National Bureau of Economic Research, 2024.

\bibitem[Ebrahimi~Kahou et~al.(2026)Ebrahimi~Kahou, Perla, and
  Pleiss]{kahou2024kernels}
Mahdi Ebrahimi~Kahou, Jesse Perla, and Geoff Pleiss.
\newblock Solving models of economic dynamics with ridgeless kernel
  regressions.
\newblock arXiv preprint 2406.01898, 2026.

\bibitem[Fern{\'a}ndez-Villaverde(2026)]{fernandezvillaverde2026}
Jes{\'u}s Fern{\'a}ndez-Villaverde.
\newblock Deep learning for solving economic models.
\newblock \emph{Journal of Economic Literature}, 64\penalty0 (3):\penalty0
  829--875, 2026.

\bibitem[Fern{\'a}ndez-Villaverde et~al.(2023)Fern{\'a}ndez-Villaverde,
  Hurtado, and Nu{\~n}o]{fernandezvillaverde2023}
Jes{\'u}s Fern{\'a}ndez-Villaverde, Samuel Hurtado, and Galo Nu{\~n}o.
\newblock Financial frictions and the wealth distribution.
\newblock \emph{Econometrica}, 91\penalty0 (3):\penalty0 869--901, 2023.

\bibitem[Han et~al.(2026)Han, Yang, and E]{han2022deepham}
Jiequn Han, Yucheng Yang, and Weinan E.
\newblock {DeepHAM}: A global solution method for heterogeneous agent models
  with aggregate shocks.
\newblock \emph{Quantitative Economics}, 17\penalty0 (2):\penalty0 297--341,
  2026.

\bibitem[Harris and Laibson(2001)]{harris2001}
Christopher Harris and David Laibson.
\newblock Dynamic choices of hyperbolic consumers.
\newblock \emph{Econometrica}, 69\penalty0 (4):\penalty0 935--957, 2001.

\bibitem[Judd(2004)]{judd2004}
Kenneth~L. Judd.
\newblock Existence, uniqueness, and computational theory for time consistent
  equilibria: A hyperbolic discounting example.
\newblock Working paper, Hoover Institution, Stanford University, 2004.

\bibitem[Judd and Schmedders(2026)]{juddschmedders2026}
Kenneth~L. Judd and Karl Schmedders.
\newblock Deep learning as a projection method for solving economic models.
\newblock NBER Working Paper 35806, National Bureau of Economic Research, 2026.

\bibitem[Jungerman(2023)]{jungerman2023}
William Jungerman.
\newblock Dynamic monopsony and human capital.
\newblock Working paper, 2023.

\bibitem[Kase et~al.(2022)Kase, Melosi, and Rottner]{kase2022estimating}
Hanno Kase, Leonardo Melosi, and Matthias Rottner.
\newblock Estimating nonlinear heterogeneous agent models with neural networks.
\newblock Discussion Paper 17391, Centre for Economic Policy Research, 2022.

\bibitem[Krusell and Smith(2003)]{krusellsmith2003}
Per Krusell and Anthony~A. Smith, Jr.
\newblock Consumption--savings decisions with quasi-geometric discounting.
\newblock \emph{Econometrica}, 71\penalty0 (1):\penalty0 365--375, 2003.

\bibitem[Krusell et~al.(2002)Krusell, Kuru{\c{s}}{\c{c}}u, and
  Smith]{krusell2002}
Per Krusell, Burhanettin Kuru{\c{s}}{\c{c}}u, and Anthony~A. Smith, Jr.
\newblock Equilibrium welfare and government policy with quasi-geometric
  discounting.
\newblock \emph{Journal of Economic Theory}, 105\penalty0 (1):\penalty0 42--72,
  2002.

\bibitem[Laibson(1997)]{laibson1997}
David Laibson.
\newblock Golden eggs and hyperbolic discounting.
\newblock \emph{Quarterly Journal of Economics}, 112\penalty0 (2):\penalty0
  443--477, 1997.

\bibitem[Levhari and Mirman(1980)]{levhari1980}
David Levhari and Leonard~J. Mirman.
\newblock The great fish war: An example using a dynamic {C}ournot-{N}ash
  solution.
\newblock \emph{The Bell Journal of Economics}, 11\penalty0 (1):\penalty0
  322--334, 1980.

\bibitem[Maliar and Maliar(2005)]{maliar2005}
Lilia Maliar and Serguei Maliar.
\newblock Solving the neoclassical growth model with quasi-geometric
  discounting: A grid-based {E}uler-equation method.
\newblock \emph{Computational Economics}, 26\penalty0 (2):\penalty0 163--172,
  2005.

\bibitem[Maliar and Maliar(2016)]{maliar2016ruling}
Lilia Maliar and Serguei Maliar.
\newblock Ruling out multiplicity of smooth equilibria in dynamic games: A
  hyperbolic discounting example.
\newblock \emph{Dynamic Games and Applications}, 6\penalty0 (2):\penalty0
  243--261, 2016.

\bibitem[Maliar and Maliar(2022)]{maliar2022classification}
Lilia Maliar and Serguei Maliar.
\newblock Deep learning classification: Modeling discrete labor choice.
\newblock \emph{Journal of Economic Dynamics and Control}, 135:\penalty0
  104295, 2022.

\bibitem[Maliar et~al.(2019)Maliar, Maliar, and Winant]{maliar2019will}
Lilia Maliar, Serguei Maliar, and Pablo Winant.
\newblock Will artificial intelligence replace computational economists any
  time soon?
\newblock CEPR Discussion Paper 14024, Centre for Economic Policy Research,
  2019.

\bibitem[Maliar et~al.(2021)Maliar, Maliar, and Winant]{maliar2021deep}
Lilia Maliar, Serguei Maliar, and Pablo Winant.
\newblock Deep learning for solving dynamic economic models.
\newblock \emph{Journal of Monetary Economics}, 122:\penalty0 76--101, 2021.

\bibitem[Payne et~al.(2024)Payne, Rebei, and Yang]{DeepSAM}
Jonathan Payne, Adam Rebei, and Yucheng Yang.
\newblock Deep learning for search and matching models.
\newblock Working paper, 2024.

\bibitem[Peleg and Yaari(1973)]{peleg1973}
Bezalel Peleg and Menahem~E. Yaari.
\newblock On the existence of a consistent course of action when tastes are
  changing.
\newblock \emph{Review of Economic Studies}, 40\penalty0 (3):\penalty0
  391--401, 1973.

\bibitem[Phelps and Pollak(1968)]{phelps1968}
Edmund~S. Phelps and Robert~A. Pollak.
\newblock On second-best national saving and game-equilibrium growth.
\newblock \emph{Review of Economic Studies}, 35\penalty0 (2):\penalty0
  185--199, 1968.

\bibitem[Prince(2023)]{prince2023understanding}
Simon J.~D. Prince.
\newblock \emph{Understanding Deep Learning}.
\newblock MIT Press, 2023.

\bibitem[Rahaman et~al.(2019)Rahaman, Baratin, Arpit, Draxler, Lin, Hamprecht,
  Bengio, and Courville]{rahaman2019}
Nasim Rahaman, Aristide Baratin, Devansh Arpit, Felix Draxler, Min Lin, Fred~A.
  Hamprecht, Yoshua Bengio, and Aaron Courville.
\newblock On the spectral bias of neural networks.
\newblock In \emph{International Conference on Machine Learning (ICML)}, 2019.

\bibitem[Samuelson(1937)]{samuelson1937}
Paul~A. Samuelson.
\newblock A note on measurement of utility.
\newblock \emph{Review of Economic Studies}, 4\penalty0 (2):\penalty0 155--161,
  1937.

\bibitem[Strotz(1956)]{strotz1956}
R.~H. Strotz.
\newblock Myopia and inconsistency in dynamic utility maximization.
\newblock \emph{Review of Economic Studies}, 23\penalty0 (3):\penalty0
  165--180, 1956.

\bibitem[Wahba(1990)]{wahba1990}
Grace Wahba.
\newblock \emph{Spline Models for Observational Data}, volume~59 of
  \emph{CBMS-NSF Regional Conference Series in Applied Mathematics}.
\newblock Society for Industrial and Applied Mathematics, Philadelphia, 1990.

\bibitem[Wang et~al.(2022)Wang, Yu, and Perdikaris]{wang2022pinn}
Sifan Wang, Xinling Yu, and Paris Perdikaris.
\newblock When and why {PINNs} fail to train: A neural tangent kernel
  perspective.
\newblock \emph{Journal of Computational Physics}, 449:\penalty0 110768, 2022.

\bibitem[Xu et~al.(2020)Xu, Zhang, Luo, Xiao, and Ma]{xu2020}
Zhi-Qin~John Xu, Yaoyu Zhang, Tao Luo, Yanyang Xiao, and Zheng Ma.
\newblock Frequency principle: {F}ourier analysis sheds light on deep neural
  networks.
\newblock \emph{Communications in Computational Physics}, 28\penalty0
  (5):\penalty0 1746--1767, 2020.

\bibitem[Zhang et~al.(2021)Zhang, Bengio, Hardt, Recht, and
  Vinyals]{zhang2021understanding}
Chiyuan Zhang, Samy Bengio, Moritz Hardt, Benjamin Recht, and Oriol Vinyals.
\newblock Understanding deep learning (still) requires rethinking
  generalization.
\newblock \emph{Communications of the ACM}, 64\penalty0 (3):\penalty0 107--115,
  2021.

\end{thebibliography}

\end{document}